\documentclass{article}
\usepackage{arxiv}

\usepackage[utf8]{inputenc} 
\usepackage[T1]{fontenc}    
\usepackage[hidelinks]{hyperref}     
\usepackage{url}            
\usepackage{booktabs}       
\usepackage{amsfonts}       
\usepackage{nicefrac}       
\usepackage{microtype}      
\usepackage{lipsum}
\usepackage{bm}
\usepackage{graphicx}
\usepackage{subcaption}
\usepackage{amsmath}
\usepackage{placeins}
\graphicspath{ {./images/} }

\title{Heat flux singularities at polyhedral vertices}

\author{
  Chunlin Wu \\
  Shanghai Institute of Applied Mathematics \\and Mechanics
  ,Shanghai University\\
  Shanghai, 200044 \\
  \texttt{chunlinwu@shu.edu.cn} \\
  \And
  Zhenhua Wei  \\
  Department of Ocean Science and Engineering\\
  Southern University of Science and Technology\\
  Shenzhen 518055, China \\
  \texttt{weizh@sustech.edu.cn} \\
}

\begin{document}
\maketitle
\begin{abstract}

This paper investigates the heat flux singularities at vertices of a polyhedral inhomogeneity embedded in infinite space. Using Eshelby's equivalent inclusion method (EIM), the inhomogeneity is simulated by the matrix and the eigen-temperature-gradient (ETG). By exploiting the local asymptotic structure of thermal fields in the vicinity of vertices, the original three-dimensional singularity problem has been successfully reduced to a one-dimensional integral equation, which is defined along the boundary of a spherical polygon. The present formulation determines the singular exponent for general polyhedral vertices with arbitrary thermal conductivity mismatches, showing that the ETG in the inhomogeneity and the heat fluxes in both material phases share the same radial singularity exponent. The formulation has recovered our recent solution for the two-dimensional triangular sector (IJSS, 114057, 2026). Numerical results reveal that the reciprocal symmetry of conductivity mismatches in the two-dimensional wedge problem does not hold in the three-dimensional case. For convex polyhedral vertices, the explicit quadratic upper bound shows that $m = \mathcal{O}(\mathcal{L}^2)$ as the perimeter of the spherical polygon tends to zero for finite and positive thermal conductivity ratios. An additional estimate shows that the singularity exponent also tends to zero for a perfectly insulated inhomogeneity in the needle-like limit, which is substantially different from the square-root singularity of a crack as the insulated wedge narrows to a slit. 

\end{abstract}

\keywords{Heat flux singularities \and Asymptotic analysis \and Equivalent inclusion method \and Polyhedral inhomogeneity}

\section{Introduction} 
Geometrical and material discontinuities in heterogeneous media generally give rise to singular local fields, even when the composite is subjected to uniform remote loading. Extensive efforts have been devoted to investigating stress and flux singularities of two-dimensional problems. Combining separation of variables and Airy's stress function, Williams \cite{Williams1952, Williams1956} formulated the determination of the stress singularity order of an angular wedge as an eigenvalue problem, which recovers the classical $r^{-0.5}$ singularity at a crack tip. Bogy utilized the Mellin transform to investigate stress singularity at bonded dissimilar orthogonal wedges \cite{Bogy1968}, and the singularity order is dependent on two dimensionless parameters, namely Dundurs' parameters \cite{dundurs1969discussion}. Dempsey and Sinclair \cite{Dempsey1979, dempsey1981singular} extended the analysis to composite wedges subjected to various boundary conditions and interface conditions, and they proposed the conditions for the occurrence of both power-law and power-logarithmic stress singularities. 

Similar singular phenomena can be found in steady-state heat conduction. Sih \cite{Sih1962} utilized the complex-variable approach to investigate the singular behavior of thermal stresses in the vicinity of a crack tip. Following the elastic composite wedge problem \cite{Dempsey1979}, Sinclair \cite{Sinclair1980} further analyzed the singular eigenfunctions of harmonic problems in composite wedges, which consider different boundary and interface conditions. Chen and Huang \cite{Chen1992} examined the singularity order of the temperature gradient of an inclined crack, which ends at the bimaterial interface. Their results demonstrate that the thermal singularity does not exhibit oscillatory features and is thus purely real. For anisotropic materials, Manti\v{c} et al. \cite{Mantic2003} derived explicit characteristic equations for multi-material corners using a linear coordinate transformation approach. Yosibash \cite{Yosibash2012} provides a systematic treatment of corner singularities in elliptic boundary value problems. 

The above works primarily focused on singularities in wedge geometries, where the boundary and interface continuity conditions were explicitly incorporated into the boundary value formulation. An alternative approach to analyzing singularities of inhomogeneities is Eshelby's equivalent inclusion method (EIM) \cite{Eshelby1957, Hatta1986}, with recent extensions to unsteady heat transfer \cite{Wu2025_rspa, Wu2026_ijss}. The inhomogeneity is replaced with matrix material properties and a proper eigen-field, which is determined by the corresponding equivalent conditions. Mura \cite{Mura1987} proposed to simulate slit-like and penny-shaped cracks using certain limiting cases of ellipsoidal voids. For an ellipsoidal void under uniform remote loading, the equivalent eigen-field is uniform inside the ellipsoid. The slit-like crack can be modeled by letting one semi-axis tend to infinity, and another tend to zero. Note that the eigen-field is spatially uniform at each stage before degeneration, but the limiting geometric features give rise to a singular field at the slit-like subdomain's tip.

However, angular inhomogeneities exhibit sharp vertices with finite opening angles, where singularities may exist without any geometric degeneration. Based on two pioneering works on Eshelby's tensors \cite{Rodin1996, Trotta2018}, the spatial uniformity of Eshelby's tensor (for interior field points) does not hold for angular polygonal/polyhedral inclusions. Even when the composite is subjected to uniform remote loading, the corresponding eigen-fields may exhibit singularities near vertices. For two-dimensional analysis, Wu and Yin \cite{Wu2024} and Yang et al. \cite{Yang2026} employed power-law singular eigenstrain and ETG and analytically evaluated their dominant effect on disturbed strain and temperature gradient, respectively. These studies demonstrated that the eigenstrain and ETG share the same singularity orders as the actual strain and temperature gradient fields, respectively.

The analysis of singularities at three-dimensional polyhedral vertices is considerably more difficult than that at two-dimensional corners. While the wedge or triangular inhomogeneity can be characterized by a single opening angle, the geometry of a polyhedral vertex should be characterized locally by the spherical polygon cut out by its tangent cone on the unit sphere \cite{LeonContreras2022}. Ba\v{z}ant and colleagues \cite{Bazant1974, Bazant1974a} investigated singularities at conical notches and inhomogeneities in potential theory and elasticity using spherical harmonics. De Smedt \cite{DeSmedt1987} evaluated the electric field at a dielectric or dielectric-metallic corner, which is obtained by solving an eigenvalue problem on the unit sphere using the finite element method (FEM). In elasticity, the effects of material mismatches and vertex geometric features on stress singularities in three-dimensional joints have been extensively investigated by FEM \cite{Koguchi2000, Miyazaki2021}. Mittelstedt and Becker \cite{Mittelstedt2006} employed the boundary finite element method to determine singularity orders and modes of three-dimensional stress singularities. Glushkov et al. \cite{Glushkov1999} combined the boundary integral equation and Mellin transform to reduce the stress singularity problem at a polyhedral vertex to a system of one-dimensional integral equations.

The efficient formulation separates thermal conductivity mismatches explicitly from the integral equation (kernel), because it allows repeated evaluations with varying material properties. Moreover, two interesting and fundamental questions arise in extending the analysis to three dimensions. (i) Does the reciprocal symmetry of the singular exponent with respect to the thermal conductivity ratio remain at polyhedral vertices? (ii) How does the singularity exponent behave as a convex polyhedral vertex approaches the needle-like limit at a finite thermal conductivity ratio? To address the two fundamental questions, the present work extends \cite{Yang2026} from two-dimensional polygonal to three-dimensional polyhedral inhomogeneities. By exploiting the asymptotic structure of the ETG, we successively reduce the original three-dimensional Fredholm integral equation to a one-dimensional integral equation along the boundary of a spherical polygon. The radial integration is performed analytically, which leaves an integral over the spherical polygon boundary, and the eventual formulation does not contain the convolution kernels. The explicit separation of thermal conductivity mismatches allows for the reuse of the discretized integral operator. The relations between the singularity orders of ETG, heat flux, and temperature gradient are established, and the two-dimensional formulation \cite{Yang2026} is recovered as a special case. 

The remainder of the paper is organized as follows. Section 2 introduces the local geometry of the polyhedral inhomogeneity and shows that the singularity orders are equivalent in steady-state and unsteady heat transfer. Section 3 presents the dimensional reduction of the EIM formulation and recovers the two-dimensional solution in our recent work \cite{Yang2026}. Section 4 compares the predictions with published results \cite{DeSmedt1987, Read2004}, examines the reciprocal conductivity ratios numerically, and derives an upper bound on the singularity exponent in the needle-like limit. Finally, some conclusive remarks are provided in Section 5.

\section{Local geometry and asymptotic behavior}
\label{sec:geo}

\begin{figure}
    \centering
    \includegraphics[width=1\linewidth]{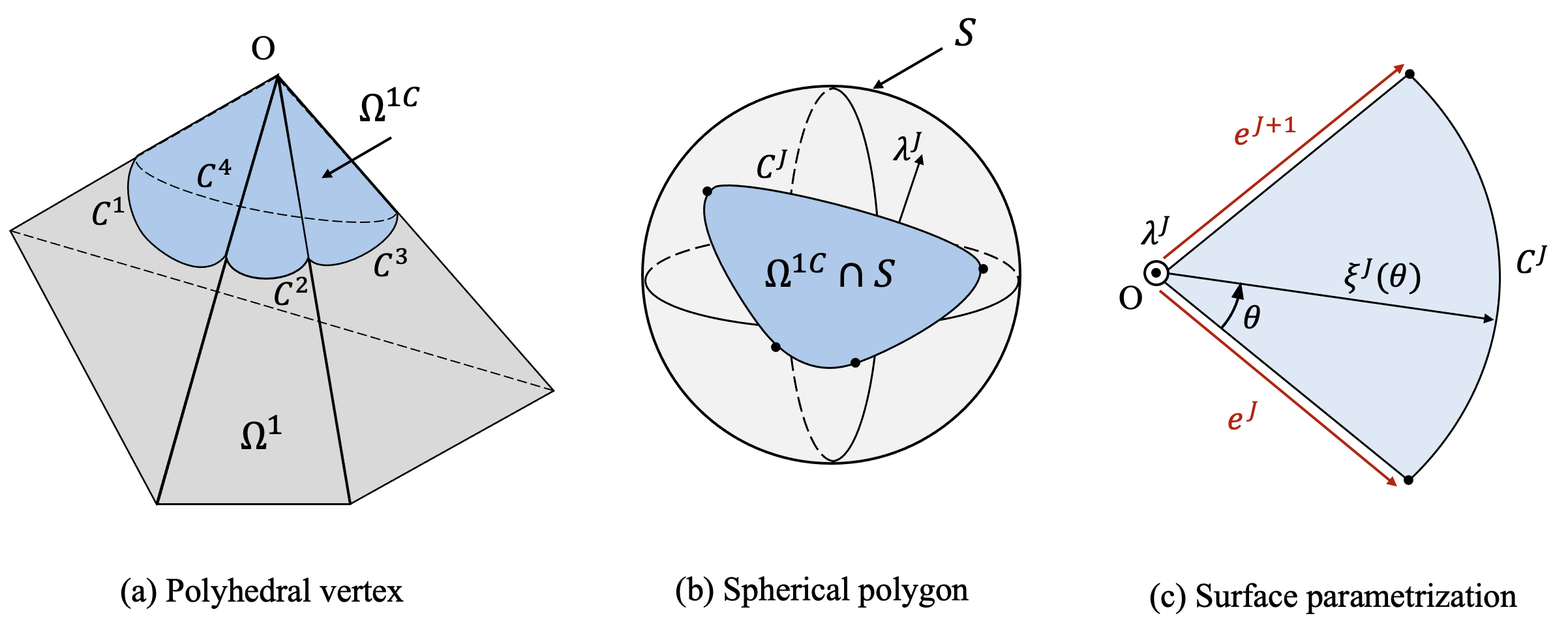}
    \caption{Schematic illustration of a polyhedral inhomogeneity $\Omega^1$ embedded in an infinite medium $\mathcal{D}$ and the local geometry at one of its vertices. (a) Tangent cone $\Omega^{1C}$ at the vertex of $\Omega^{1}$; (b) Spherical polygon $\Omega^{1C} \cap S$ with boundary arcs $C^{J}$ and outward normal vectors $\bm{\lambda}^{J}$; (c) Parametrization of the $J^{th}$ surface by the radial directional vector $\bm{\xi}^{J}$. }
    \label{fig:geometry}
\end{figure}

Consider a polyhedral inhomogeneity $\Omega^{1}$ embedded in an infinite medium $\mathcal{D}$.  Without loss of generality, the origin of the Cartesian coordinate system is placed at the vertex of interest. As Fig. \ref{fig:geometry} (a) shows, extending the faces incident on the vertex defines the tangent cone $\Omega^{1C}$. To characterize the local geometry of the vertex, a unit sphere $S$ centered at the origin is introduced. The intersection of $\Omega^{1C}$ with $S$ defines a spherical polygon, as illustrated in Fig. \ref{fig:geometry} (b). The boundary of the spherical polygon consists of $N$ arcs $C^{J}$ ($J=1,2,\ldots, N$), where $N$ refers to the number of surfaces meeting at the vertex. The outward unit normal vector of the $J^{th}$ surface is denoted by $\bm{\lambda}^J$, which is normal to the arc $C^{J}$ and tangent to the unit sphere $S$ along this arc. Subsequently, Fig. \ref{fig:geometry} (c) illustrates the parametrization of the $J^{th}$ surface of the polyhedral cone. Each surface is a planar sector bounded by two rays from the vertex with unit directional vectors $\bm{e}^{J}$ and $\bm{e}^{J+1}$, with the cyclic convention $\bm{e}^{N+1} = \bm{e}^1$. Therefore, an arbitrary point located within the sector can be characterized as $\textbf{x} = r \bm{\xi}^J(\theta)$, where $r = |\textbf{x}|$ is the radial distance from the vertex and $\bm{\xi}^J(\theta)$ is the unit radial vector, $\theta \in [0, \theta^J]$ and $\theta^J = \cos^{-1} (\bm{e}^J \cdot \bm{e}^{J+1})$.

In general, the matrix and the polyhedral inhomogeneity exhibit different thermal properties. Each material phase is homogeneous and isotropic, with thermal conductivity $K^{I}$ and volumetric heat capacity $C_p^{I}$. The superscripts $I = 0$ and $I = 1$ refer to the matrix and the inhomogeneity, respectively. For compact notation, we define the thermal conductivity ratio $\kappa = K^1 / K^0$. In the absence of internal heat sources, the transient heat equation in each material phase can be written as,

\begin{equation}
    \nabla \cdot \bm{q}^I(\textbf{x}, t) + C_p^I \frac{\partial u^I(\textbf{x}, t)}{\partial t} = 0
    \label{eq:heat_eqn}
\end{equation}
where $u^I$ and $\bm{q}^I$ are the temperature and heat flux of the $I^{th}$ material phase, respectively. Substituting Fourier's law, $\bm{q}^I = -K^I \nabla u^I$, into Eq. (\ref{eq:heat_eqn}) provides, 

\begin{equation}
    K^I \nabla^2 u^I(\textbf{x}, t) - C_p^I \frac{\partial u^I(\textbf{x}, t)}{\partial t} = 0
    \label{eq:gov_eqn}
\end{equation}

Perfect thermal contact requires continuity of temperature and the normal (component of) heat flux across the interface. As shown in Fig. \ref{fig:geometry} (b), the local geometry of the polyhedral vertex is completely characterized by the spherical polygon, which is independent of the overall geometric shape and dimensions of the inhomogeneity. This geometric feature motivates the introduction of spherical coordinates centered at the vertex. By expressing $\textbf{x} = r \bm{\xi}$, the Laplacian operator can be decomposed into its radial and angular parts, such as $\nabla^2 = \frac{\partial^2}{\partial r^2} + \frac{2}{r}\frac{\partial}{\partial r} +\frac{1}{r^2}\nabla_S^2$, where $\nabla_{S}^2$ denotes the surface Laplacian on the unit spherical shell $S$. Substituting this expression into Eq. (\ref{eq:gov_eqn}) and multiplying both sides by $r^{2}$ gives, 

\begin{equation}
    r^2 \frac{\partial^2 u^I}{\partial r^2} + 2 r \frac{\partial u^I}{\partial r} + \nabla_{S}^2 u^I = \frac{C_p^I}{K^I} r^2 \frac{\partial u^I}{\partial t} 
    \label{eq:sph_gov}
\end{equation}
where the Cauchy-Euler linear operator satisfies $\left( r^2 \frac{\partial^2}{\partial r^2} + 2 r \frac{\partial}{\partial r} \right) r^m = m (1 + m) r^m$. Hence, the radial differential operator preserves the radial power of a homogeneous temperature field. As Fig. \ref{fig:geometry} (b-c) shows the radial independence of the angular geometry of the polyhedral cone, the separation of the radial and angular dependences of the leading-order temperature variation in the vicinity of the vertex can be performed. This study considers that the temperature remains bounded and continuous, but the temperature gradients or heat flux may diverge at the vertex, with the singularity distribution $r^{-m}$, where $m \in (0, 1)$. For a particular polyhedral vertex, the asymptotic solution can be assumed in the form 

\begin{equation}
    u^I(\textbf{x}, t) = u^V(t) + r^{1-m} F^I(\bm{\xi}, t) + o(r^{1-m})
    \label{eq:temp_asy}
\end{equation}
where $u^V$ denotes the temperature at the polyhedral vertex, and $F^I(\bm{\xi}, t)$ describes the angular dependence of the leading-order temperature distribution at a prescribed time $t$. At fixed time $t$, we assume that the temperature change rate remains bounded as $r \to 0$. Substituting Eq. (\ref{eq:temp_asy}) into Eq. (\ref{eq:sph_gov}) provides, 

\begin{equation}
    r^{1-m} \left[ (1 - m) (2 - m) F^I(\bm{\xi}, t) + \nabla_{S}^2 F^I(\bm{\xi}, t) \right] + o(r^{1-m}) = \mathcal{O}(r^{2})
    \label{eq:term_term}
\end{equation}
Dividing both sides by $r^{1-m}$ and taking the limit $r \rightarrow 0^+$, the eigenvalue problem for the heat transfer can be formulated as, 

\begin{equation}
    (1 - m) (2 - m) F^I + \nabla_{S}^2 F^I = 0
    \label{eq:eigen_s}
\end{equation}
Moreover, since the radial direction is parallel to each surface of the polyhedral cone, the dot product $\bm{\xi}^J \cdot \bm{\lambda}^J = 0$. Hence, the interface continuity conditions required by the perfect thermal contact can be expressed in terms of the angular dependence $F^I$, 

\begin{equation}
    \begin{aligned}
    F^0(\bm{\xi}, t) = F^1(\bm{\xi}, t), \quad  \nabla_{S} F^0(\bm{\xi}, t) \cdot \bm{\lambda}^J = \kappa \, \nabla_{S} F^1(\bm{\xi}, t) \cdot \bm{\lambda}^J, \quad \bm{\xi} \in C^J
    \end{aligned}
    \label{eq:continuity_F}
\end{equation}
where the property $\nabla F^I = \left( \frac{\partial F^I}{\partial r} \bm{\xi}^J + \frac{1}{r}\nabla_{S} F^I \right)$ is applied. Under the stated assumptions, Eqs. (\ref{eq:eigen_s}) and (\ref{eq:continuity_F}) are identical to those obtained under steady-state heat conduction. Hence, the transient and steady-state heat conduction admit the same heat flux (or temperature gradient) singularity exponents for a given polyhedral geometry and thermal conductivity ratio $\kappa$. Specifically, Eqs. (\ref{eq:eigen_s}) and (\ref{eq:continuity_F}) reveal that the admissible exponents are independent of the volumetric heat capacities under the stated assumptions. However, the magnitudes of the singular thermal fields may change with time. 

\section{Formulation}
As discussed in Section \ref{sec:geo}, the transient and steady-state heat conduction share the same singularity exponents for a given polyhedral vertex and thermal conductivity ratio. In this section, the equivalent inclusion method (EIM) for steady-state heat conduction \cite{Hatta1986} is applied to evaluate the local disturbances caused by the polyhedral inhomogeneity in terms of the eigen-temperature-gradient (ETG). Using the asymptotic structure of the ETG, i.e., radial and angular dependence, and Gauss' theorem, the three-dimensional Fredholm integral equations are successively reduced to two-dimensional surface integral equations, and eventually to a one-dimensional integral equation along the boundary of the spherical polygon $C^{J}$. Unlike most EIM formulae, the one-dimensional integral equation does not rely on the convolution operator. Moreover, the present one-dimensional integral equation explicitly separates the material mismatch ratio ($\kappa$) from the integral operator. For a fixed geometry and a prescribed value of $m$, the same discretized operator and its associated coefficient can be reused for different conductivity ratios. 

\subsection{Formulation of the equivalent inclusion method}
In the absence of the internal heat source and temporal loadings, the governing equation in Eq. (\ref{eq:gov_eqn}) reduces to the steady-state case, 

\begin{equation}
    -\nabla \cdot \left[ K(\textbf{x}) \nabla u(\textbf{x)} \right] = 0
\end{equation}
where $K(\textbf{x})$ refers to the thermal conductivity. Based on Michelitsch et al. \cite{Michelitsch2003}, the thermal conductivity can be expressed as, 

\begin{equation}
    K(\textbf{x}) = K^0 + (K^1 - K^0) \Theta(\textbf{x}) = K^0 \left[ 1 + (\kappa - 1) \Theta(\textbf{x}) \right]
\end{equation}
where $\Theta(\textbf{x})$ is the characteristic function of $\Omega^{1}$, which equals to one inside the inhomogeneity and zero outside. Following the equivalent inclusion method (EIM) by Hatta and Taya \cite{Hatta1986}, the inhomogeneity $\Omega^{1}$ is replaced by the matrix material and a distributed eigen-temperature-gradient (ETG) $\bm{u}^*$ within $\Omega^{1}$. The governing equation can be reformulated as, 

\begin{equation}
    -K^0 \nabla \cdot \left[ \nabla u(\textbf{x}) - \bm{u}^*(\textbf{x}) \right] = 0 \quad \text{or} \quad -K^0 \nabla^2 u(\textbf{x}) = \underbrace{-K^0 \nabla \cdot \bm{u}^*(\textbf{x})}_{\text{equivalent heat source}}
    \label{eq:gov_etg}
\end{equation}
where the term on the right-hand side of the equation is the ``equivalent heat source''. It should be emphasized that when the field point is located within the matrix phase, the ETG vanishes, which implies that the ETG is nonzero only within the subdomain $\Omega^1$, i.e., $\bm{u}^*(\textbf{x}) = \Theta(\textbf{x}) \bm{u}^*(\textbf{x})$. Since the present study focuses on the determination of the singularity exponent, the incident temperature field, whose gradient is bounded and continuous in the vicinity of the polyhedral vertex, does not contribute to the leading-order singular terms of the temperature gradient. For simplicity, the same notation is also used for the overall and disturbed temperature gradients. Based on the steady-state thermal Green's function, the disturbance by the ETG can be expressed through the domain integral, 

\begin{equation}
\begin{split}
    u(\textbf{x}) & = -K^0\int_{\mathcal{D}} G(\textbf{x}, \textbf{x}') u^*_{i,i'}(\textbf{x}') \thinspace d\textbf{x}' \\ & = -K^0 \int_{\mathcal{D}} \frac{\partial}{\partial x_i'} \left[ G(\textbf{x}, \textbf{x}') u^*_{i}(\textbf{x}') \right] \thinspace d\textbf{x}' + K^0 \int_{\mathcal{D}} G_{,i'}(\textbf{x}, \textbf{x}') u_{i}^*(\textbf{x}') \thinspace d\textbf{x}' \\ 
    & = \underbrace{-K^0 \int_{\partial \mathcal{D}} v_i(\textbf{x}') G(\textbf{x}, \textbf{x}') u_i^*(\textbf{x}') \thinspace d\textbf{x}'}_{\text{Zero}} - K^0 \int_{\mathcal{D}} G_{,i}(\textbf{x}, \textbf{x}') u_i^*(\textbf{x}') \thinspace d\textbf{x}' \\ 
    & = - K^0 \int_{\Omega^1} G_{,i}(\textbf{x}, \textbf{x}') u_i^*(\textbf{x}') \thinspace d\textbf{x}'
\end{split}
    \label{eq:int_etg}
\end{equation}
where $\bm{v}$ refers to the unit outward normal vector on $\partial \mathcal{D}$, which represents the boundary at infinity; the partial derivative $(.)_{,i'}$ stands for the partial differentiation with respect to $x_{i}'$. The steady-state thermal Green's function of the homogeneous material can be written as, 

\begin{equation}
    G(\textbf{x}, \textbf{x}') = \frac{1}{4 \pi K^0} \phi, \quad \phi = \frac{1}{|\textbf{x} - \textbf{x}'|}
    \label{eq:thermal_gf}
\end{equation}
where the property $G_{,i}(\textbf{x}, \textbf{x}') = -G_{,i'}(\textbf{x}, \textbf{x}')$ holds for the full-space Green's function. Since the ETG vanishes outside the inhomogeneity $\Omega^1$, the boundary integral in Eq. (\ref{eq:int_etg}) over $\partial \mathcal{D}$ also vanishes. Although the derivation of Eq. (\ref{eq:int_etg}) is a routine procedure in the EIM, it is retained here to distinguish the application of Gauss' theorem over the entire domain $\mathcal{D}$ from its subsequent application over the inhomogeneity $\Omega^1$. 

Note that the present formulation is different from the conventional formulation of Eshelby's tensors for heat conduction. In the classical Eshelby's problem, for an ellipsoidal inclusion, a uniform ETG produces uniform interior temperature-gradient disturbances. Because Eshelby's tensor of a polyhedral inclusion is no longer uniform for interior field points \cite{Rodin1996, Trotta2018}, the assumption of uniform ETG can result in significant numerical errors. To improve the approximation accuracy, the polynomial-form eigenstrain with particle domain discretization is applied for elasticity \cite{Wu2021}. In the present problem, the ETG is an unknown field that can exhibit power-law singularities at the polyhedral vertex. Such a finite approximation of the ETG can seldom capture the drastic variation in the vicinity of the vertex. Hence, instead of using simple polynomial approximations, the present study treats the singularity exponents of the ETG and the angular distribution of the singular field as unknowns, which can be determined through the equivalent heat flux condition.

According to the EIM, the equivalent inclusion and the original inhomogeneity are required to exhibit identical heat flux fields. Retaining the leading-order singular terms in the temperature gradients provides, 

\begin{equation}
    -K^0 \left[ u_{,i}(\textbf{x}) - u_i^*(\textbf{x}) \right] = -K^1 u_{,i}(\textbf{x}) \quad \text{and} \quad u_{i}^* = (1 - \kappa) u^1_{,i}, \quad \textbf{x} \in \Omega^{1}
    \label{eq:etg}
\end{equation}
Substituting Eq. (\ref{eq:etg}) into Eq. (\ref{eq:int_etg}) and taking partial differentiation with respect to $x_{i}$ yield the three-dimensional Fredholm integral equation, 

\begin{equation}
    u_{,i}(\textbf{x}) = -K^0 (1 - \kappa) \int_{\Omega^1} G_{,ij}(\textbf{x}, \textbf{x}') u_{,j'}(\textbf{x}') \thinspace d\textbf{x}'
    \label{eq:3D_int}
\end{equation}

Before inserting the asymptotic expansion in Eq. (\ref{eq:temp_asy}) (partial derivatives), the following subsection performs a dimensional reduction, reducing Eq. (\ref{eq:3D_int}) to a two-dimensional integral equation.

\subsection{Dimensional reduction to a two-dimensional integral equation}
To perform the dimensional reduction, this subsection seeks to apply Gauss' theorem using the integration by parts. Interchanging the partial differentiation between $\textbf{x}$ and $\textbf{x}'$, Eq. (\ref{eq:3D_int}) can be rewritten as, 

\begin{equation}
\begin{split}
    u_{,i}(\textbf{x}) & = K^0 (1 - \kappa) \frac{\partial}{\partial x_i} \int_{\Omega^1} G_{,j'}(\textbf{x}, \textbf{x}') u_{,j'}(\textbf{x}') \thinspace d\textbf{x}' \\ & 
    = K^0 (1 - \kappa) \frac{\partial}{\partial x_i} \left\{ \int_{\Omega^1}  \frac{\partial}{\partial x_j'} \left[ G(\textbf{x}, \textbf{x}') u_{,j'}(\textbf{x}') \right] \thinspace d\textbf{x}' - \underbrace{\int_{\Omega^1} G(\textbf{x}, \textbf{x}') u_{,j'j'}(\textbf{x}') \thinspace d\textbf{x}'}_{\text{Zero}} \right\} \\
    & = K^0 (1 - \kappa) \int_{\partial \Omega^1} G_{,i}(\textbf{x}, \textbf{x}') \lambda_j(\textbf{x}') u_{,j'}(\textbf{x}') \thinspace d\textbf{x}'
\end{split}
    \label{eq:3D_int_pre}
\end{equation}
where the original three-dimensional integral equation has been reduced to the two-dimensional case. Because the thermal fields in each material phase must satisfy the governing equation, $-K^I \nabla^2 u^I = 0$, the divergence of the temperature gradient and its associated ETG both vanish within the inhomogeneity. Therefore, the volume integral in the second line vanishes accordingly. Thanks to the dimensional reduction in Eq. (\ref{eq:3D_int_pre}), the original problem to determine the ETG in the equivalent inclusion is now reformulated to determine the ETG surface density on the boundary, 

\begin{equation}
    u_{,i}(\textbf{x}) = K^0 \int_{\partial \Omega^1} G_{,i}(\textbf{x}, \textbf{x}') M(\textbf{x}') \thinspace d\textbf{x}', \quad M(\textbf{x}') = \lambda_j(\textbf{x}') u_{j}^*(\textbf{x}') = (1 - \kappa) \lambda_j(\textbf{x}') u_{,j}(\textbf{x}')
    \label{eq:surf_1}
\end{equation}
where $\bm{\lambda}$ is the unit outward normal vector of the inhomogeneity. Although the original integral equation has been reduced to a surface integral equation, the scalar field $M$ distributed over the matrix-inhomogeneity interface remains unknown. Based on the equivalent heat flux condition, the surface density $M$ is related to the normal component of the temperature gradient on the interior side of the interface. It should be emphasized that the ETG vanishes in the matrix phase, and thus its exterior limit at the interface is zero. Therefore, to establish an integral equation for $M$, the following evaluates the normal derivative of the disturbed temperature at the field point $\textbf{x}$ approaching the interface from the inside of the inhomogeneity. 

However, due to the strongly singular behavior of the kernel function (the first-order partial derivative of the Green's function), special attention is required to handle the limiting process. Following the common procedure in the boundary element method \cite{Beer2008}, consider a fixed point $\textbf{y}$ in the interior of the $J^{th}$ surface of the polyhedral inhomogeneity and a field point $\textbf{x} = \textbf{y} + h \bm{\lambda}^J$, where $h>0$ and $h<0$ correspond to exterior and interior field points, respectively. On a circular area centered at $\textbf{y}$ and contained in the $J^{th}$ surface, $\textbf{x}' = \textbf{y} + b \bm{p}$, where $b \bm{p}$ is the tangential vector from $\textbf{y}$ to the source point $\textbf{x}'$ and $|\bm{p}| = 1$. Hence, $h = \bm{\lambda}^J \cdot (\textbf{x} - \textbf{x}')$ and $|\textbf{x} - \textbf{x}'| = \sqrt{b^2 + h^2}$.

Taking a tiny circular area with radius $d_0$ around the interior point $\textbf{y}$, the surface density $M$ can be decomposed into two parts, $M(\textbf{x}') = M(\textbf{y}) + [M(\textbf{x}') - M(\textbf{y})]$. Substituting the decomposed surface density into Eq. (\ref{eq:surf_1}) and multiplying both sides with $\bm{\lambda}^J$ provides, 

\begin{equation}
\begin{split}
    \lambda_i^J u_{,i}(\textbf{x}) &= K^0 M(\textbf{y}) \int_{\epsilon} G_{,i}(\textbf{x}, \textbf{x}') \lambda_i^J \thinspace d\textbf{x}' + K^0 \int_{\epsilon} G_{,i}(\textbf{x}, \textbf{x}') \lambda_i^J [M(\textbf{x}') - M(\textbf{y})] \thinspace d\textbf{x}' \\ & + K^0 \int_{\partial \Omega^1 - \epsilon} G_{,i} (\textbf{x},\textbf{x}') \lambda_i^J M(\textbf{x}')\thinspace d \textbf{x}' = \mathcal{I}^0 + \mathcal{I}^1 + \mathcal{I}^2
\end{split}
    \label{eq:surf_2}
\end{equation}
where $\epsilon$ denotes the tiny circular area. 

\noindent (i) The evaluation of $\mathcal{I}^0$

The first integral of Eq. (\ref{eq:surf_2}) can be evaluated explicitly as, 

\begin{equation}
    \mathcal{I}^0 = -\frac{M(\textbf{y})}{4 \pi} \int_0^{2 \pi} \int_{0}^{d_0} \frac{bh}{(b^2 + h^2) ^{3/2}} \thinspace d b \thinspace d\psi = - \frac{M(\textbf{y})}{2} \text{sgn}(h) + \frac{h M(\textbf{y})}{2 \sqrt{d_0^2 + h^2}}
    \label{eq:int_fir}
\end{equation}
where $\text{sgn}(.)$ is the sign function. When $d_0$ is a fixed and positive quantity and $h$ approaches zero, the above integral becomes, $\mathcal{I}^0 = -0.5 M(\textbf{y})$ when $h \to 0^+$, and $\mathcal{I}^0 = 0.5 M(\textbf{y})$ when $h \to 0^-$. Here, $h \to 0^+$ and $h \to 0^-$ correspond to the field point approaching the exterior and interior of the inhomogeneity, respectively. It is worth noting that the limiting values of $\mathcal{I}^0$ are independent of $d_0$ of the circular area. 

\noindent (ii) The evaluation of $\mathcal{I}^1$

For the second integral, consider the variable transformation $b = |h| s$, which provides, 

\begin{equation}
    \mathcal{I}^1 = -\frac{\text{sgn}(h)}{4 \pi} \int_{0}^{2\pi}\int_0^{d_0 / |h|} \frac{s}{( 1 + s^2 )^{3/2}} \left[ M(\textbf{x}') - M(\textbf{y}) \right] \thinspace ds\thinspace d\psi 
    \label{eq:int_sec}
\end{equation}
Although the surface density $M$ may become singular and unbounded in the vicinity of the polyhedral vertex, the present limiting procedure is conducted at a fixed interior point $\textbf{y}$ of the planar surface. Hence, $d_0$ can be selected sufficiently small such that $M$ is continuous and bounded over the entire tiny circular area. For any fixed $s$, the distance between $\textbf{x}'$ and $\textbf{y}$ becomes $|h| s$, which approaches zero when $h \to 0$. Therefore, $[M(\textbf{x}') - M(\textbf{y})] \to 0$ when $h \to 0$. Based on $\int_0^\infty \frac{s}{(1+s^2)^{3/2}} \thinspace ds = 1$ and Lebesgue's dominated convergence theorem (see Theorem 1.34) in \cite{Rudin1987}, the second integral tends to zero as $h \to 0^\pm$. 

\noindent (iii) The evaluation of $\mathcal{I}^2$

For the third integral $\mathcal{I}^2$, because the point $\textbf{y}$ has been excluded from the integration domain, the limiting procedure can be directly applied on the integral, which provides, 

\begin{equation}
    \lim_{h \rightarrow 0^\pm} \mathcal{I}^2 = -\frac{1}{4 \pi} \int_{\partial \Omega^1 - \varepsilon} \frac{\bm {\lambda}^J \cdot (\textbf{y}-\textbf{x}')} {|\textbf{y}-\textbf{x}'|^3}  M(\textbf{x}')\thinspace d\textbf{x}'
    \label{eq:int_thi}
\end{equation}
Moreover, an important geometric feature of the polyhedral inhomogeneity is that when the field and source points are located on the same planar surface, the distance vector $\textbf{y} - \textbf{x}'$ is perpendicular to the unit normal vector $\bm{\lambda}^J$. Therefore, the contribution from the same planar surface vanishes, which can be excluded from the evaluation process. 

Based on the three integrals in Eqs. (\ref{eq:int_fir}), (\ref{eq:int_sec}), and (\ref{eq:int_thi}), the two-dimensional integral equation for the surface density can be constructed as, (at interior side of the interface, $h \to 0^-$)

\begin{equation}
\begin{split}
    \lim_{h \to 0^-} \lambda_{i}^J u_{,i}(\textbf{x}) = \frac{1}{2} M(\textbf{y}) - \frac{1}{4 \pi}
    \int_{\partial \Omega^1 - \epsilon} \frac{ \lambda_i^J (y_i - x_i')} {[(y_j - x_j') (y_j - x_j')]^{3/2}} M(\textbf{x}')\thinspace d\textbf{x}'
\end{split}
    \label{eq:2D_int}
\end{equation}

Based on Eq. (\ref{eq:surf_1}), the surface density $M(\textbf{y}) = (1 - \kappa) \lambda_i^J u_{,i}(\textbf{y})$ ($\kappa \neq 1$), the term $\lim_{h \to 0^-} \lambda_{i}^J u_{,i}(\textbf{x}) = M(\textbf{y}) / (1 - \kappa)$. Therefore, Eq. (\ref{eq:2D_int}) can be further simplified as, 

\begin{equation}
    \frac{1 + \kappa}{2(1-\kappa)} M(\textbf{x}) + \frac{1}{4 \pi} \int_{\partial \Omega^1 - \epsilon} \frac{ \lambda_i^J (x_i - x_i')} {[(x_j - x_j') (x_j - x_j')]^{3/2}} M(\textbf{x}')\thinspace d\textbf{x}' = 0
    \label{eq:surf_int}
\end{equation}
where the limiting point $\textbf{y}$ has been relabeled as $\textbf{x}$, which can be any interior point of the polyhedral faces. Note that the above integral equation is understood to hold at the leading singular order. The original three-dimensional Fredholm integral equation has now been reduced to a two-dimensional Fredholm integral equation, and the unknown is the scalar surface density $M$. Although Eq. (\ref{eq:surf_int}) can be handled by discretizing the entire interface between the polyhedral inhomogeneity and the matrix, it is computationally expensive, especially when only the local singular behavior at the polyhedral vertex is of interest. Specifically, the asymptotic structure in Section \ref{sec:geo} allows the radial and angular dependences of the leading-order singular term of $M$ to be separated. Therefore, the radial integration can be performed analytically, reducing the two-dimensional integral equation to a one-dimensional integral equation along the boundary of the spherical polygon $\Omega^{1C} \cap S$.

\subsection{Dimensional reduction to a one-dimensional integral equation}

To investigate the local singular behavior of the heat flux, this subsection utilizes the surface parametrization shown in Fig. \ref{fig:geometry} (c). In particular, assume the field and source points located in the $J^{th}$ and $L^{th}$ planar surface of the inhomogeneity's interface, respectively, which can be parametrized as, $\textbf{x} = r \bm{n}^J$ and $\textbf{x}' = \rho \bm{\xi}^L$, where $r = |\textbf{x}|$, $\rho = |\textbf{x}'|$, $\bm{n}^J \in C^{J}$ and $\bm{\xi}^L \in C^{L}$ are unit directional vectors. 

In the following, $F$ denotes the angular temperature function $F^{1}$ evaluated on the inhomogeneity side of the interface. Following the asymptotic structure defined in Eq. (\ref{eq:temp_asy}), the temperature gradient at the source point on the $L^{th}$ surface can be expressed as, 

\begin{equation}
\begin{split}
    u_{,i'}(\textbf{x}') = \frac{\partial}{\partial x_i'} \left( \rho^{1-m} F(\bm{\xi}^L) \right) = (1 - m) \rho^{-m} \xi^L_i F(\bm{\xi}^L) + \rho^{1-m} \frac{\partial F(\bm{\xi}^L)}{\partial \xi^L_j} \frac{\delta_{ij} - \xi_i^L \xi_j^L}{\rho} 
\end{split}
\label{eq:temp_grad}
\end{equation}
where the geometric properties $\frac{\partial \rho}{\partial x_i'} = \xi_i^L$ and $\frac{\partial \xi^L_i}{\partial x_j'} = (\delta_{ij} - \xi^L_i \xi_j^L) / \rho$ are applied. Specifically, the tangential differential operator $(\nabla_{S}')_{i} = (\delta_{ij} - \xi^L_i \xi_j^L) \partial \xi^L_j$. Based on Eq. (\ref{eq:etg}), the ETG can be written as, 

\begin{equation}
    u_{i}^* = \rho^{-m} \mathcal{A}_i(\bm{\xi}^L), \quad \mathcal{A}_{i}(\bm{\xi}^L) = (1 - \kappa) \left[ (1 - m) F(\bm{\xi}^L) \xi^L_i + (\nabla_{S}' F(\bm{\xi}^L))_{i} \right]
    \label{eq:etg_radial}
\end{equation}
Substituting the expression of ETG into Eq. (\ref{eq:surf_1}), the surface density can be defined as, 

\begin{equation}
    M(\textbf{x}') = M(\rho \bm{\xi}^L) = \rho^{-m} \lambda^L_i \mathcal{A}_i(\bm{\xi}^L) = (1 - \kappa) \rho^{-m} \lambda^L \cdot \nabla_S' F(\bm{\xi}^L) = \rho^{-m} a(\bm{\xi}^L)
    \label{eq:surf_dense}
\end{equation}
where the identity $\bm{\lambda}^L \cdot \bm{\xi}^L = 0$ is applied. Because the source point is located on the $L^{th}$ surface, the surface tangential vector $\bm{\xi}^L$ is perpendicular to the surface normal vector $\bm{\lambda}^L$. With the surface parametrization in Fig. \ref{fig:geometry} (c), the distance between the field and source points can be written as $|\textbf{x} - \textbf{x}'| = \sqrt{r^2 + \rho^2 - 2 r \rho c}$, where $c = \bm{\xi}^L \cdot \bm{n}^J$ and $c \in [-1, 1]$. Therefore, the leading-order singular contribution in the integral in Eq. (\ref{eq:surf_int}) can be expressed as, 

\begin{small}
\begin{equation}
\begin{split}
    \frac{1}{4 \pi} \int_{\partial \Omega^1 - \varepsilon} \frac{\lambda^J_i (x_i - x_i')}{[(x_j - x_j') (x_j - x_j')]^{3/2}} M(\textbf{x}') \thinspace d\textbf{x}' & = -\frac{1}{4 \pi} \sum_{\substack{L = 1 \\ L \neq J}}^{N} \int_{C^L} \int_{0}^{\infty} \frac{\lambda^J_i \xi_i^L }{(r^2 + \rho^2 - 2 r \rho c)^{3/2}} \rho^{2-m} a(\bm{\xi}^L) \thinspace d \rho \thinspace dl_{\xi} \\
    & = -\frac{1}{4 \pi} \sum_{\substack{L = 1 \\ L \neq J}}^{N} \int_{C^L} \lambda^J_i \xi_i^L a(\bm{\xi}^L) \int_{0}^{\infty} \frac{\rho^{2 - m}}{(r^2 + \rho^2 - 2 r \rho c)^{3/2}} \thinspace d \rho \thinspace dl_{\xi}
\end{split}
\label{eq:inf_int}
\end{equation}
\end{small}
where the contribution from the $J^{th}$ surface vanishes identically due to the orthogonality between $\bm{\lambda}^J$ and $\bm{\xi}^J$. The upper limit of the radial integration is taken to be infinity; in our recent works on the singularities of the two-dimensional triangular inhomogeneities \cite{Wu2024, Yang2026}, the radial integration limits are taken to be $\rho \in [0, 1]$, because the contribution from the far-end integral limits does not affect the singular behaviors at the vertex. Although the same physical implication applies to the present three-dimensional singular analysis, this treatment does not follow directly from the two-dimensional case because the kernel functions differ. Hence, a brief justification for extending the radial integral limit to infinity is provided in \ref{sec:just}. 

The infinite integral limit is used to facilitate the analytical derivation of the radial integral below. To evaluate the radial integral analytically, the dimensionless radial variable $z = \rho / r$ is introduced, and thus the radial integration in Eq. (\ref{eq:inf_int}) can be further written as, 

\begin{equation}
    \int_0^\infty \frac{\rho^{2- m}}{(r^2 + \rho^2 - 2 r \rho c)^{3 / 2}} \thinspace d\rho = r^{-m} \int_0^\infty \frac{z^{2 - m}}{(1 + z^2 - 2 z c)^{3 / 2}} \thinspace dz = r^{-m} \mathcal{E}(m, c)
    \label{eq:trans_rad}
\end{equation}
where the radial dependence has been explicitly factored out as $r^{-m}$, which leaves the dimensionless radial integral $\mathcal{E}(m, c)$. Therefore, the original surface integral can be further reduced to a contour integral along the boundary of the spherical polygon. By introducing the variable $w = 1 / (1 + z)$, the radial integral in Eq. (\ref{eq:trans_rad}) can be further expressed in terms of the Appell hypergeometric function of the first kind as, 

\begin{equation}
\begin{split}
    \mathcal{E}(m, c) & = \int_0^1 \frac{w^{m-1} (1 - w)^{2-m}}{[ 1 - 2(1 + c) w + 2 ( 1 + c) w^2  ]^{3/2}} \, dw = \frac{1}{2} \Gamma (3 - m) \, \Gamma(m) F_{1} \left( m; \frac{3}{2}, \frac{3}{2}; 3; \eta_1, \eta_2 \right) 
\end{split}
\label{eq:apell}
\end{equation}
where $\eta_1, \eta_2 = 1 + c \pm i \sqrt{1 - c^2}$; $\Gamma(.)$ refers to the complete Gamma function, and $F_{1}(.)$ is the Appell hypergeometric function of the first kind. Interestingly, due to the particular relationship between the two complex conjugate arguments, i.e., $\eta_1$ and $\eta_2$, the Appell hypergeometric function of the first kind can be further reduced to a Gauss hypergeometric function using a single real variable,

\begin{equation}
    \mathcal{E}(m,c) = \frac{ \Gamma(m) \Gamma(3-m) }{2} {}_2F_1 \left(m, 3-m; 2; \frac{1+c}{2} \right)
    \label{eq:gauss_hyper}
\end{equation}
where ${}_2F_1(.)$ denotes the Gauss hypergeometric function. The detailed derivation of Eq. (\ref{eq:gauss_hyper}) from Eq. (\ref{eq:apell}) is provided in \ref{sec:reduce}. The primary reason to employ the Gauss hypergeometric function is to facilitate convenient numerical implementation, as only real-valued quantities are involved. 

Substituting Eq. (\ref{eq:gauss_hyper}) and Eq. (\ref{eq:trans_rad}) together into Eq. (\ref{eq:surf_int}) provides the one-dimensional integral equation. Since this paper only focuses on the leading-order singularity exponent $m$, only the coefficients associated with the power-law function $r^{-m}$ are retained, which yields the one-dimensional Fredholm integral equation along the boundary contour of the spherical polygon, 

\begin{equation}
    r^{-m} \left[ \frac{1 + \kappa}{2 (1 - \kappa)} a(\bm{n}^J) - \frac{1}{4 \pi} \sum_{\substack{L = 1 \\ L \neq J}}^N \int_{C^L} \lambda^J_i \xi_{i}^L \mathcal{E}(m, c) a(\bm{\xi}^L) \thinspace dl_\xi \right] = 0
    \label{eq:1d_int}
\end{equation}
where the common factor $r^{-m}$ can be dropped for the subsequent eigenvalue analysis. Note that Eq. (\ref{eq:1d_int}) is still a Fredholm integral equation, which is linear in the unknown density $a$ but nonlinear in the singularity exponent $m$. Unlike the conventional volume integral or area integral formulation of Eshelby's equivalent inclusion method, the present integral equation no longer involves an explicit convolution operation. Moreover, an important feature is the explicit separation of the material mismatches ($\kappa$) from the integral operator, i.e., the factor $\frac{1 + \kappa}{2 (1 - \kappa)}$. Consequently, for a prescribed polyhedral geometry and the (trial) singularity exponent $m$,  the same discretized operator (coefficient matrix) can be reused for different thermal conductivity ratios, which can be useful for root-finding procedures. To solve the nonlinear eigenvalue problem, for completeness, the numerical implementation, convergence, and efficiency tests are provided in \ref{sec:num_conv}.

\subsection{Special case: recovery of the two-dimensional singular analysis}
\label{sec:recov_2d}

Consider a two-dimensional triangular sector with opening angle $2 \beta$ ($0 < \beta < \pi / 2$), see Fig. 1 in \cite{Yang2026}. Following the surface parametrization in Fig. \ref{fig:geometry} (c), let $\bm{\xi}^J$ and $\bm{\lambda}^J$ denote the unit directional vector along the $J^{th}$ ray directed away from the vertex and the associated outward unit normal vector, respectively. When the field and source points are located on the boundary (edges), $\textbf{x} = r \bm{n}^J$ and $\textbf{x}' = \rho \bm{\xi}^L$. The two-dimensional steady-state thermal Green's function and its normal derivative at the field point are given by, 

\begin{equation}
    G^{2D}(\textbf{x}, \textbf{x}') = -\frac{1}{2 \pi K^0} \ln |\textbf{x} - \textbf{x}'|, \qquad \frac{\partial G^{2D}(\textbf{x}, \textbf{x}')}{\partial \lambda^J} = -\frac{\rho \sin 2 \beta}{2 \pi K^0 (r^2 + \rho^2 - 2 r \rho \cos 2 \beta)}
    \label{eq:2d_gre_func}
\end{equation}
where the properties $\bm{\lambda}^J \cdot (\textbf{x} - \textbf{x}') = r \bm{\lambda}^J \cdot \bm{n}^J - \rho \bm{\lambda}^J \cdot \bm{\xi}^L = \rho \sin 2 \beta$ and $|\textbf{x} - \textbf{x}'|^2 = r^2 + \rho^2 - 2 r \rho \bm{n}^J \cdot \bm{\xi}^L = r^2 + \rho^2 -2 r \rho \cos 2\beta$ are applied. Following the dimensional reduction process in Eq. (\ref{eq:surf_1}), the $M^J(r) = \mathcal{A}^J r^{-m}$ is denoted as the leading-order singular edge density on the $J^{th}$ ray, where $\mathcal{A}^J$ is constant and $0 < m < 1$. Based on Eq. (\ref{eq:surf_int}), the one-dimensional integral equation can be constructed as,

\begin{equation}
    \frac{1 + \kappa}{2 (1 - \kappa)} M^J(\textbf{x}) - K^0 \int_0^\infty \frac{\partial G^{2D}(\textbf{x}, \textbf{x}')}{\partial \lambda^J} M^L(\textbf{x}') \thinspace d\textbf{x}' = 0
    \label{eq:edge_int}
\end{equation}
where the one-dimensional integral equation for two-dimensional singular analysis is simpler than that of the present three-dimensional problem. Note that the two-dimensional problem only involves two rays (edges) and the contributions vanish when the field and source points are located on the same ray. By canceling the common power-law factor $r^{-m}$ and simplifying the edge integral term in Eq. (\ref{eq:edge_int}), the one-dimensional integral equation about the edge density $\mathcal{A}^{J}$ can be obtained, 

\begin{equation}
    \mathcal{A}^J = -\frac{1 - \kappa}{1 + \kappa} \frac{\sin 2 \beta}{\pi} \mathcal{A}^L \int_0^\infty \frac{w^{1-m}}{1 + w^2 - 2 w \cos 2 \beta} \thinspace dw = -\frac{1 - \kappa}{1 + \kappa} \frac{\sin [(1 - m) (\pi - 2\beta)]}{\sin m \pi} \mathcal{A}^L
    \label{eq:2d_case_eqn}
\end{equation}
where the detailed derivation of the radial integration is provided in \ref{sec:2d_radial} using Beta functions. Hence, the system to solve $\mathcal{A}^{1}$ and $\mathcal{A}^2$ can be constructed, 

\begin{equation}
    \begin{bmatrix} 
    \mathcal{A}^1 \\ \mathcal{A}^2
    \end{bmatrix} = -\frac{1 - \kappa}{1 + \kappa} \frac{\sin [(1 - m) (\pi - 2\beta)]}{\sin m \pi} 
     \begin{bmatrix} 0 & 1 \\ 1 & 0 \end{bmatrix}
    \begin{bmatrix} \mathcal{A}^1 \\ \mathcal{A}^2 \end{bmatrix}
    \label{eq:matrix_2d}
\end{equation}
Moving all terms to the left of Eq. (\ref{eq:matrix_2d}), a homogeneous system can be obtained, where a nontrivial solution requires the determinant of the coefficient matrix to be zero, which yields, 

\begin{equation}
    1 =  \left( \frac{1 - \kappa}{1 + \kappa} \right)^2 \csc^2 m \pi \thinspace \sin^2[(1-m)(\pi - 2\beta)]
    \label{eq:2d_final}
\end{equation}
Using the trigonometric identity $\sin [(1 - m) ( \pi - 2 \beta)] = \sin [2 (1 - m) \beta + m \pi]$ and $\kappa = K^1 / K^0$, the above equation can be equivalently written as, 

\begin{equation}
    -(K^0 + K^1)^2 + (K^0 - K^1)^2 \csc^2 m \pi \thinspace \sin^2 \left[ 2 (1 - m) \beta + m \pi \right] = 0
    \label{eq:2d_trans_det}
\end{equation}
Since $m \in (0, 1)$ and $\kappa \neq 1$, Eq. (\ref{eq:2d_trans_det}) is identical to Eq. (27) in our recent work \cite{Yang2026}, which analytically recovers the two-dimensional singular formulation. An interesting feature is that replacing $\kappa$ by its reciprocal $1 / \kappa$ in Eq. (\ref{eq:2d_final}) leaves the singularity exponent unchanged, and the similar property applies to Eq. (\ref{eq:2d_trans_det}). For an insulated inhomogeneity $\kappa = 0$, the root becomes $m = (\pi - 2 \beta) / (2 \pi - 2 \beta)$, which results in $1/2$ in the slit-like cracking limit. Since the present dimensional reduction framework recovers the analytical two-dimensional singular formulation, the following numerical verifications will only focus on three-dimensional problems. 

\section{Numerical verification and discussion}
This section provides numerical verification of the present one-dimensional integral equation, whose predictions are compared with published results in the literature \cite{DeSmedt1987, Read2004}. Subsequently, the heat flux singularities at the vertex of a regular tetrahedral inhomogeneity, tall tetrahedron, and right square pyramid are investigated over a range of thermal conductivity ratios. The breakdown of the reciprocal symmetry of the singularity exponent with respect to the thermal conductivity ratio is investigated. Finally, a needle-like tetrahedral inhomogeneity is considered to illustrate the influence of the geometric features on the strength of the singularity orders.

\subsection{Numerical verification}
De Smedt \cite{DeSmedt1987} determined the singularity exponents at dielectric corners by solving an angular eigenvalue problem on the unit sphere. In each homogeneous, charge-free phase, the potential satisfies Laplace's equation, which shares a similar mathematical structure with the present heat conduction case. The results in Figs. 4 and 5 in \cite{DeSmedt1987} were obtained using the spherical finite element method (FEM) in the curved coordinates. Specifically, the author considers the tetrahedron with three equal faces and an arbitrary opening angle $\theta_{2}$. Based on the convergence test in \ref{sec:num_conv}, each of the three arcs ($N = 3$) is discretized into $16$ segments with $p = 11$ Gauss quadrature points per segment, which forms a system with $528$ unknowns. To simulate the opening angle $\theta_{2}$, this subsection considers the height-to-base-edge ratio, where the height refers to the distance from the apex to the bottom triangular surface. The base-edge is the side length of the bottom triangular surface. Hence, the height-to-base-edge ratio equals $\cot \theta_{2} / \sqrt{3} $. Four thermal conductivity ratios $\kappa = 0.01, 0.1, 10$, and $100$ are considered. Note that the reference points are extracted using the Digitizer tool in OriginLab. The resolution of the published figures limits the accuracy of the values.

\begin{figure}
    \centering
    \includegraphics[width=1\linewidth]{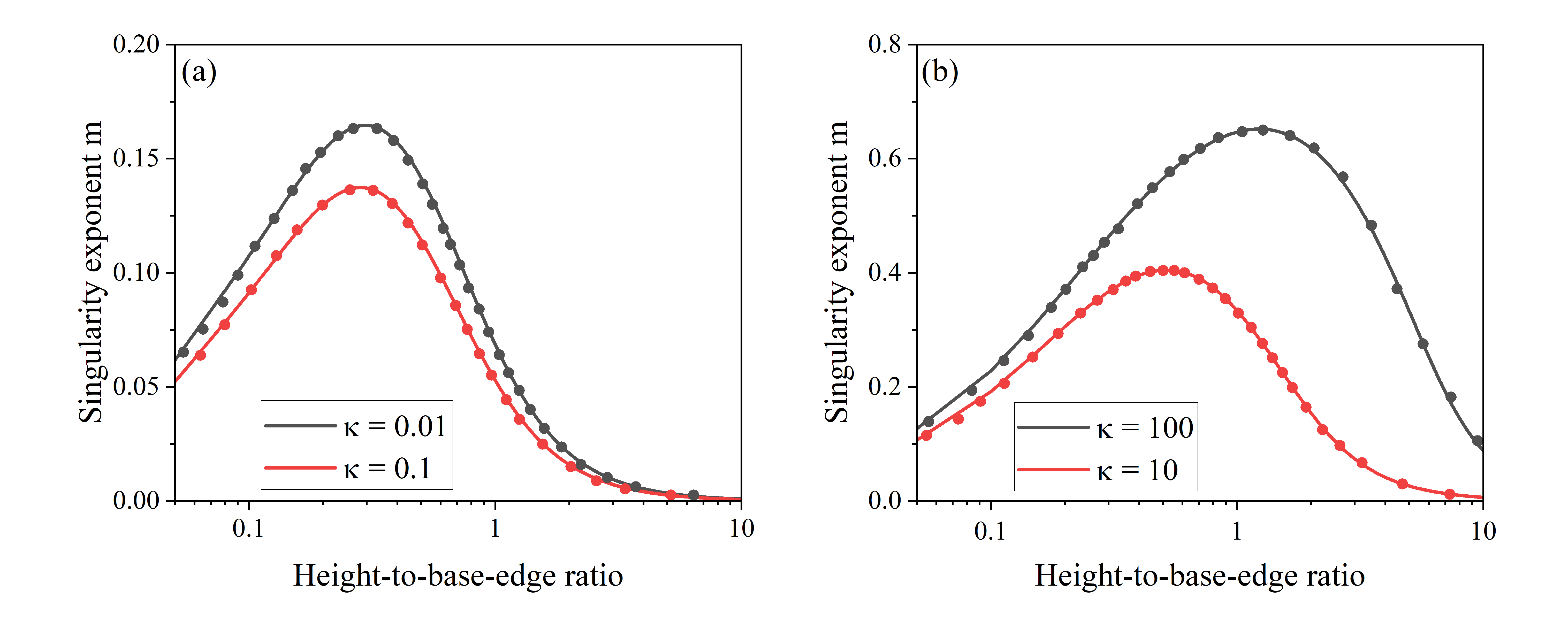}
    \caption{Comparison and variation of the singularity exponent $m$ versus the height-to-base-edge ratio $[0.05, 10]$ against the reference \cite{DeSmedt1987}, (a) $\kappa = 0.01, 0.1$ and (b) $\kappa = 10, 100$. The results predicted by the present one-dimensional integral formulation are plotted as curves, while the reference results are plotted as scatter dots.
    }
    \label{fig:verify}
\end{figure}

Fig. \ref{fig:verify} presents the variation of the singularity exponent $m$ versus the height-to-base-edge ratio $[0.05, 10]$. Excellent agreement can be observed between the present predictions and those reported by De Smedt \cite{DeSmedt1987}. In particular, an interesting feature is that the singularity exponent $m$ exhibits a non-monotonic dependence on the height-to-base-edge ratio for four different thermal conductivity ratios. When the height-to-base-edge ratio increases, the singularity exponent first increases to a maximum and then decreases as the tetrahedron becomes more slender. Such a phenomenon implies that a sharper polyhedral vertex does not necessarily lead to a stronger heat flux singularity, which is in contrast to the two-dimensional void cases. For the two-dimensional triangular voids in Figs. 2 and 3 of \cite{Yang2026}, the singularity exponent decreases with the increasing opening angle. 

Such singular behaviors may be physically interpreted in terms of the competing effects of geometric sharpening and the diminishing solid angle subtended by the inhomogeneity at the polyhedral vertex. For instance, consider a nearly flat tetrahedron: the three lateral surfaces become approximately coplanar, and the local interface approaches a planar one. When the height increases, the increasingly pronounced geometric discontinuity promotes heat flux concentration in the vicinity of the vertex. However, the increase in the height-to-base-edge ratio reduces the solid angle occupied by the inhomogeneity, which diminishes its influence on local heat conduction for a fixed and finite conductivity ratio. 

Moreover, for highly conducting inhomogeneities, i.e., $\kappa = 10, 100$, the location of the maximum singularity exponent shifts toward greater height-to-base-edge ratios as the thermal conductivity ratio increases. For instance, the maximum singularity exponent $m$ increases from approximately $0.405$ to $0.652$, and the respective height-to-base-edge ratios shift from $0.52$ to $1.23$. The results may be interpreted as the two competing effects associated with the increasing slenderness of the inhomogeneity. As previously discussed, the sharpened polyhedral vertex can lead to a stronger concentration of heat flux in its vicinity, but the cross-sectional area of the inhomogeneity decreases, which restricts its capacity to conduct heat. Therefore, an increase in thermal conductivity may partially compensate for this reduction in the cross-sectional area. This may explain why the peak shifts toward more slender geometries as $\kappa$ increases. 

In addition to the FEM predictions, the present one-dimensional formulation is further compared against the three-dimensional boundary integral equations by Read \cite{Read2004}, which investigate singularities of the regular tetrahedron and the cube. Based on the convergence tests in \ref{sec:num_conv}, each arc is divided into $2 P = 24$ segments, and the number of Gauss quadrature points is $p = 11$. Hence, the total number of unknowns is $792$ for both cases. The thermal conductivity ratio is $\kappa = \infty$, which corresponds to $\lim_{\kappa \to \infty} (1 + \kappa) / (2 (1 - \kappa)) = -1/2$ in Eq. (\ref{eq:1d_int}). We use its limiting value $-1/2$ for a perfectly conductive inhomogeneity, which avoids the need to specify a large finite value of $\kappa$. 

\begin{table}
    \centering
    \caption{
    Comparison of the heat flux singularity exponent $m$ at the vertices of perfectly conductive inhomogeneities ($\kappa \to \infty$) against the predictions (in Table II) \cite{Read2004}.
    }
    \label{tab:read_vertex}
    \begin{tabular}{lccc}
        \toprule
        Geometry & Present method & Read ($n_2$)
        & Read ($n_1+n_3$) \\
        \midrule
        Regular tetrahedron & 0.6778
        & $0.677\pm0.004$ & $0.673\pm0.008$ \\
        Cube & 0.5458
        & $0.536\pm0.005$ & $0.540\pm0.004$ \\
        \bottomrule
    \end{tabular}
\end{table}

As Table \ref{tab:read_vertex} shows, the predictions on tetrahedral inclusions by the present one-dimensional integral equation fall within both error ranges reported by Read \cite{Read2004}. Specifically, for the cube inhomogeneity, the relative differences between the present result and the two estimates of Read are $1.83\%$ and $1.07 \%$, respectively. Compared to the estimation by Greenfield and Monastyrski \cite{Greenfield2004} (which is listed in Table II \cite{Read2004}, $0.5454$), the relative error is only $0.07\%$. It should be emphasized that Read determined the singularity exponents by fitting power-law functions to the computed charges on boundary elements near the vertices. However, the present formulation directly determines the singularity exponent by solving the one-dimensional integral equation, which avoids the dependence on the selection of the radial fitting interval.

\subsection{Loss of reciprocal symmetry of the singularity exponent}

\begin{figure}
    \centering
    \includegraphics[width=0.5\linewidth]{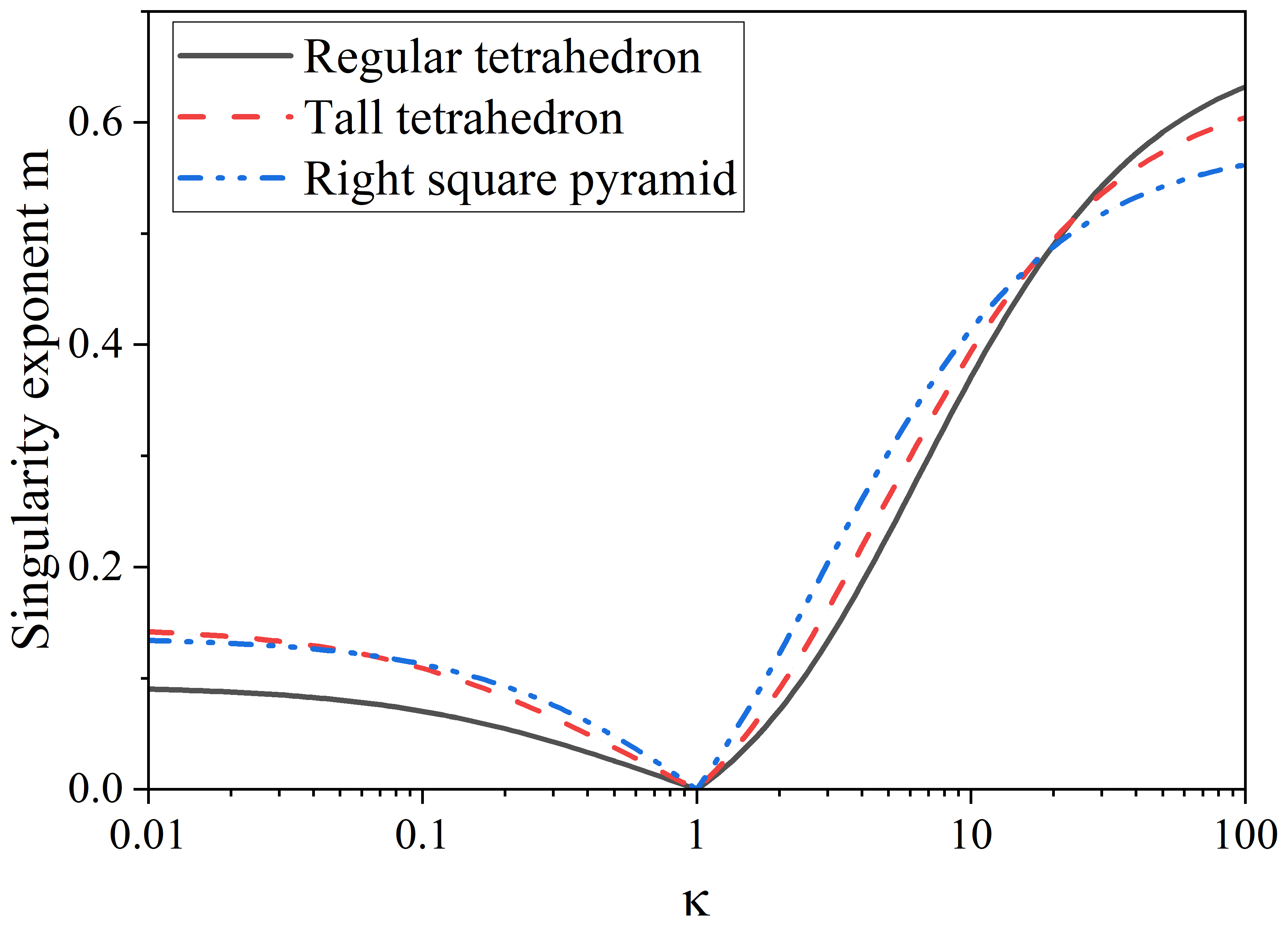}
    \caption{Comparison and variation of the singularity exponent $m$ with thermal conductivity ratio $\kappa \in [0.01, 100]$ at the apex of a regular tetrahedron, a base vertex of a tall tetrahedron (height-to-base-edge ratio 2), and the apex of a right square pyramid (height-to-base-edge ratio $ \sqrt{2} / 2$).}
    \label{fig:kappa_test}
\end{figure}

Fig. \ref{fig:kappa_test} shows the variation of the singularity exponent $m$ with the thermal conductivity ratio $\kappa \in [0.01, 100]$. The singularity exponents are investigated for three geometries, which are the apex of a regular tetrahedron, a base vertex of a tall tetrahedron (height-to-base-edge ratio 2), and the apex of a right square pyramid (height-to-base-edge ratio $ \sqrt{2} / 2$). When $\kappa = 1$, the material mismatch vanishes, and thus the singularity exponent $m$ is zero. For all three geometries considered, the singularity exponent increases monotonically as the thermal conductivity ratio deviates from unity in either direction. However, it can be observed that a pronounced asymmetry exists between the two branches of the three curves. In particular, the singularity exponent related to a highly conducting inhomogeneity is greater than that related to its reciprocal counterpart. This phenomenon substantially differs from the reciprocal symmetry for two-dimensional triangular sector inhomogeneities in Section \ref{sec:recov_2d}.

A highly conductive inhomogeneity provides a more direct path for heat conduction, while a poorly conductive inhomogeneity forces heat to flow around it. In the former case, the progressive reduction in the cross-sectional area available for heat conduction promotes local heat flux concentration. The distinctions may account for the substantially different singular behaviors observed under reciprocal thermal conductivity ratios. Moreover, another interesting phenomenon is the order of singularities among the three geometries considered above. For example, when $\kappa = 10$, the right square pyramid exhibits the strongest singularity, which is followed by the tall tetrahedron (base vertex) and the regular tetrahedron. However, the singularity sequence is reversed when $\kappa = 100$. These observations imply that the singularity exponent is jointly dependent on both the local vertex geometry and the thermal conductivity ratios. Specifically, a smaller solid angle, such as that of the regular tetrahedron among the three cases, restricts the amount of heat transported through the vertex region. When the thermal conductivity increases, these restrictions may be alleviated. Hence, a sharper vertex may not exhibit a stronger heat flux singularity for a prescribed thermal conductivity ratio.

\subsection{Heat flux singularities in the needle-like limit}
For a perfectly insulated two-dimensional triangular sector inhomogeneity $\kappa = 0$, Eq. (\ref{eq:2d_trans_det}) recovers the square-root singularity exponent associated with the classical slit-like crack as the opening angle $2 \beta \to 0$. However, a natural and fundamental question arises whether a similar limiting behavior can exist in three-dimensional singular analysis. To address this fundamental question, this subsection investigates the singularity exponent at the apex of a tetrahedral inhomogeneity in the needle-like limit, and provide mathematical justifications on the bounds of the singularity exponent $m$. 

To derive the bounds for the singularity exponent, this subsection first examines the integral in Eq. (\ref{eq:1d_int}), 

\begin{equation}
    \mathcal{F}_m(\bm{n}^J, \bm{\xi}^L) = \frac{1}{2 \pi} \int_0^\infty \frac{-(\bm{\lambda}^J \cdot \bm{\xi}^L) \, z^{2 - m} }{(1 + z^2 - 2 z c)^{3/2}} \thinspace dz
    \label{eq:kernel_ori}
\end{equation}
For compactness, this subsection introduces $\sigma = -\bm{\lambda}^J \cdot \bm{\xi}^L$ and $\mathcal{R} = |z \bm{n}^J - \bm{\xi}^L| = (1 + z^2 - 2 z c)^{1/2}$, where $\bm{n}^J$ and $\bm{\xi}^L$ are unit directional vectors from the vertex to the field point and source points, respectively. For a convex polyhedral cone, $\sigma \geq 0$. Hence, Eq. (\ref{eq:kernel_ori}) can be expressed as, 

\begin{equation}
    \mathcal{F}_m(\bm{n}^J, \bm{\xi}^L) = \frac{1}{2\pi} \int_0^\infty \frac{\sigma z^{2 - m}}{\mathcal{R}^3} \thinspace dz, \quad \mathcal{T}_m(\bm{\xi}^L) = \int_{C} \mathcal{F}_m(\bm{n}^J, \bm{\xi}^L) \thinspace dl_n = \int_{C} \mathcal{F}_{1} dl_n + \int_{C} (\mathcal{F}_m - \mathcal{F}_1) \thinspace dl_n
    \label{eq:diff_int}
\end{equation}
where the above decomposition separates the integral into a purely geometric contribution and a difference related to the singularity exponent $m$. 

\noindent (i) The evaluation of the first integral: 

The first integral ($m = 1$) can be evaluated, 

\begin{equation}
    \mathcal{T}_{1}(\bm{\xi}^L) = \int_C \mathcal{F}_1 \thinspace dl_n = \frac{1}{2\pi} \int_C \int_0^\infty \frac{\sigma}{\mathcal{R}^3} z \thinspace dz \thinspace dl_n = \frac{2 \pi - \gamma}{2 \pi} = 1 - \frac{\gamma}{2 \pi}
    \label{eq:geometry_limit}
\end{equation}
where $z \thinspace dz \thinspace dl_n$ is the differential surface area of the polyhedral cone at the distance $z$ from the polyhedral vertex. Because the outward unit normal $\bm{\lambda}^J$ is perpendicular to $\bm{n}^J$, one obtains $\frac{\sigma}{\mathcal{R}} = \bm{\lambda}^J \cdot \frac{z\bm{n}^J - \bm{\xi}^L}{\mathcal{R}}$, which becomes the cosine of the angle between the outward unit normal and the directional vector (from the source to the field point). Hence, $\sigma z \thinspace dz \thinspace dl_n / \mathcal{R}^3$ is the differential solid angle subtended by the conical surface element at the source point. For a fixed source point located in the interior of a surface of the convex polyhedral cone, all inward directions form a hemisphere with a solid angle of $2 \pi$. Among these directions, those parallel to rays lying inside the polyhedral cone can occupy a solid angle of the polyhedral vertex $\gamma$. Therefore, the total solid angle subtended by the conical surface at the source point is $2 \pi - \gamma$, which depends only on the geometric feature of the polyhedral vertex.

For compactness of notation, the summation over individual arcs is absorbed into a single contour integral over the entire boundary of the spherical polygon. The contributions from the same arc $J = L$ vanish, and the superscripts $J$ and $L$ are omitted in the following derivation. 

\noindent (ii) The evaluation of the second difference integral: 

The original $\mathcal{F}_m$ is decomposed into two integral segments, $z \in [0, 1]$ and $z \in [1, \infty)$. For the second segment, this subsection introduces the integral variable $w = 1 / z$, 

\begin{equation}
    \begin{split}
    \mathcal{F}_m &= \frac{1}{2\pi} \int_0^1 \frac{\sigma z^{2 - m}}{\mathcal{R}^3} \thinspace dz + \frac{1}{2\pi} \int_1^\infty \frac{\sigma z^{2 - m}}{\mathcal{R}^3} \thinspace dz = \frac{1}{2\pi} \int_0^1 \frac{\sigma z^{2 - m}}{\mathcal{R}(z)^3} \thinspace dz - \frac{1}{2\pi} \int_1^0  \frac{\sigma w^{m - 1}}{\mathcal{R}(w)^3} \thinspace dw \\
    & = \frac{1}{2\pi} \int_0^1 \frac{\sigma (z^{2 - m} + z^{m - 1})}{\mathcal{R}^3} \thinspace dz
    \end{split}
\end{equation}

Hence, the second difference integral in Eq. (\ref{eq:diff_int}) can be expressed as, 

\begin{equation}
    \begin{split}
    \int_{C} (\mathcal{F}_{m} - \mathcal{F}_{1}) \thinspace dl_n = \frac{1}{2 \pi} \int_{C} \int_0^1 z^{m-1} \frac{\sigma}{\mathcal{R}} \frac{1 - z^{1 - m}}{\mathcal{R}} \frac{1 - z^{2 - m}}{\mathcal{R}} \thinspace dz \thinspace dl_n
    \end{split}
    \label{eq:diff_int_final}
\end{equation}
The following discusses the bounds (inequalities) of each term in the integral. For the first term $\frac{\sigma}{\mathcal{R}}$, as previously mentioned, it is the cosine of the angle between the outward unit normal and the directional vector, which satisfies $0 \leq \frac{\sigma}{\mathcal{R}} \leq 1$. For the second term, using the triangle inequality, one obtains, 

\begin{equation}
\begin{aligned}
    1 = |\bm{\xi}| \leq |z \bm{n} - \bm{\xi}| + |z \bm{n}| = \mathcal{R} + z \quad \text{and} \quad 1 - z \leq \mathcal{R} \\
    1 - z^{1 - m} \leq 1 - z \leq \mathcal{R} \quad \text{and} \quad 0 \leq \frac{1 - z^{1 - m}}  {\mathcal{R}} \leq 1
    \label{eq:term_2}
\end{aligned}
\end{equation}
where the singularity exponent $m \in (0, 1)$, $|\bm{n}| = |\bm{\xi}| = 1$, and the integral variable $z \in [0, 1]$. For the third term, it can be expressed as, 

\begin{equation}
    1 - z^{2-m} \leq 1 - z^2 = (1 - z) (1 + z) \leq 2 (1 - z) \leq 2 \mathcal{R} \quad \text{and} \quad 0 \leq \frac{1 - z^{2 - m}}{\mathcal{R}} \leq 2
    \label{eq:term_3}
\end{equation}

Therefore, combining the inequality for $\sigma / \mathcal{R}$, $(1 - z^{1 - m}) / \mathcal{R}$ in Eq. (\ref{eq:term_2}), and $(1 - z^{2 - m}) / \mathcal{R}$ in Eq. (\ref{eq:term_3}) together, the integral in Eq. (\ref{eq:diff_int_final}) can be bounded as, 

\begin{equation}
    0\leq \int_{C} (\mathcal{F}_m - \mathcal{F}_1) \thinspace dl_n \leq \frac{1 \cdot 1 \cdot 2}{2 \pi} \int_{C} \int_0^1 z^{m - 1} \thinspace dz \thinspace dl_n = \frac{\mathcal{L}}{m \pi} 
    \label{eq:lin_limit}
\end{equation}
where $\mathcal{L}$ refers to the perimeter of the spherical polygon on the unit spherical shell. The inequality can be obtained as, 

\begin{equation}
    \mathcal{T}_1 \leq \mathcal{T}_m \leq 1 + \frac{\mathcal{L}}{m \pi}
    \label{eq:T_m_limit}
\end{equation}

Based on Eq. (\ref{eq:1d_int}), we cancel the common factor $r^{-m}$ and take absolute values. For a convex polyhedral cone, $\mathcal{F}_{m} \geq 0$, and the inequality gives, 

\begin{equation}
    |a(\bm{n})| = \left| \frac{1 - \kappa}{1 + \kappa} \int_{C} \mathcal{F}_{m}(\bm{n}, \bm{\xi}) \thinspace a(\bm{\xi}) \thinspace dl_\xi \right| \leq \left| \frac{1 - \kappa}{1 + \kappa} \right| \int_{C} \mathcal{F}_{m}(\bm{n}, \bm{\xi}) \thinspace |a(\bm{\xi})| \thinspace dl_\xi
    \label{eq:a_abs_1}
\end{equation}
Integrating the inequality in Eq. (\ref{eq:a_abs_1}) over the field direction $\bm{n}$ along $C$ and interchanging the order of integration provides, 

\begin{equation}
    \int_{C} |a(\bm{n})| \thinspace dl_n \leq \left| \frac{1 - \kappa}{1 + \kappa} \right| \int_{C} \int_{C} \mathcal{F}_m(\bm{n}, \bm{\xi}) \thinspace |a(\bm{\xi})| \thinspace dl_{\xi} \thinspace d l_{n} = \left| \frac{1 - \kappa}{1 + \kappa} \right| \int_C \underbrace{\left[ \int_{C} \mathcal{F}_m(\bm{n}, \bm{\xi}) \thinspace dl_n\right]}_{\mathcal{T}_m} |a(\bm{\xi})| \thinspace dl_\xi 
    \label{eq:a_abs_ine}
\end{equation}
where the order of integration with respect to $dl_n$ and $dl_\xi$ has been interchanged. Using the inequality in Eq. (\ref{eq:T_m_limit}) and noting the upper bound of $\mathcal{T}_m$ is independent of $\bm{\xi}$, Eq. (\ref{eq:a_abs_ine}) can be further expressed as, 

\begin{equation}
\begin{split}
    \int_{C} |a(\bm{n})| \thinspace dl_n \leq \left| \frac{1 - \kappa}{1 + \kappa} \right| \int_{C} \mathcal{T}_m (\bm{\xi}) \, |a(\bm{\xi})| \thinspace dl_\xi \leq \left| \frac{1 - \kappa}{1 + \kappa} \right| \left( 1 + \frac{\mathcal{L}}{m \pi} \right) \int_{C} \thinspace |a(\bm{\xi})| \thinspace dl_\xi
\end{split}
\label{eq:a_abs_final}
\end{equation}
For a nontrivial solution of the density $a$, the integral $\int_{C} |a(\bm{n})| \thinspace dl_n$ is finite and positive. Dividing Eq. (\ref{eq:a_abs_final}) by this integral and rearranging provides the inequality for the singularity exponent $m$, 

\begin{equation}
    \begin{split}
    1 \leq \left| \frac{1 - \kappa}{1 + \kappa} \right| \left( 1 + \frac{\mathcal{L}}{m \pi} \right), \quad 0 \leq m \leq \frac{\left| \dfrac{1 - \kappa}{1 + \kappa} \right|\mathcal{L}}{\pi \left(1 - \left| \dfrac{1 - \kappa}{1 + \kappa} \right|\right)}
    \end{split}
    \label{eq:needle_bound}
\end{equation}

The inequality above establishes a linear upper bound on the singularity exponent $m$, which is jointly governed by the thermal conductivity ratio and the perimeter of the spherical polygon on the unit sphere. In particular, in the needle-like limit, the perimeter of the spherical polygon vanishes, from which it follows that $\lim_{\mathcal{L} \to 0} m = 0$. It should be emphasized that this conclusion holds for any fixed, finite, and positive thermal conductivity ratio, regardless of whether the inhomogeneity is more or less conductive than the matrix. Furthermore, the conclusion imposes no restrictions on the specific geometric shapes of the polyhedral vertex and its associated spherical polygon except the convexity assumption. It reveals that the disappearance of the power-law singularity $r^{-m}$ is a general geometric consequence of the needle-like limit, which is not a feature specific to a particular polyhedral geometry. When the thermal conductivity ratio $\kappa \to 0$ or $\kappa \to \infty$, the above conclusion cannot be directly applied. Detailed derivations are provided in \ref{sec:insulated_needle} to show that, when $\kappa = 0$ (the perfectly insulated case), the singularity exponent must vanish in the needle limit as well. In contrast, the two-dimensional limit case ($2 \beta \to 0$) recovers the classical square-root heat flux singularity at the tip of a perfectly insulated crack.

Although Eq. (\ref{eq:needle_bound}) has proved the disappearance of the heat flux singularity in the needle-like limit, an interesting question is how fast the singularity exponent vanishes with the perimeter of the spherical polygon. A closer examination of Eq. (\ref{eq:diff_int_final}) shows that the geometric dependence of $\sigma / \mathcal{R}$ has been neglected in Eq. (\ref{eq:lin_limit}), where its upper bound value is simply taken as $1$. Since the outward unit normal vector $\bm{\lambda}$ is perpendicular to $\bm{n}$, and the length of a chord cannot be longer than the half perimeter of the boundary $C$, it can be obtained that $0 \leq \sigma = \bm{\lambda} \cdot (\bm{n} - \bm{\xi}) \leq |\bm{n}-\bm{\xi}| \leq \frac{\mathcal{L}}{2}$. Using the property in Eq. (\ref{eq:term_2}) and $0 \leq \sigma/\mathcal{R} \leq 1$, the geometric dependence can be introduced to form the inequality,
\begin{equation}
    \frac{\sigma}{\mathcal{R}} = (1-z) \frac{\sigma}{\mathcal{R}} + z \frac{\sigma}{\mathcal{R}}
    \leq \sigma + z \leq \frac{\mathcal{L}}{2} + z
\end{equation}

Using the inequalities in Eqs. (\ref{eq:term_2}) and (\ref{eq:term_3}) and substituting the above inequality in Eq. (\ref{eq:diff_int_final}) provides, 

\begin{equation}
    \mathcal{T}_m(\bm{\xi}) \leq 1 + \frac{\mathcal{L}}{\pi} \int_0^1 z^{m-1} \left( \frac{\mathcal{L}}{2} + z \right) \thinspace dz = 1 + \frac{\mathcal{L}^2}{2 m \pi} + \frac{\mathcal{L}}{(m+1)\pi}
\end{equation}
Following the same procedures as in Eqs. (\ref{eq:a_abs_1}) - (\ref{eq:a_abs_final}), the inequality can be obtained as $1 \leq \left| \frac{1 - \kappa}{1 + \kappa} \right| \left( 1 + \frac{\mathcal{L}^2}{2 m \pi} +\frac{\mathcal{L}}{\pi} \right)$. Rearranging the inequality, a quadratic upper bound on the singularity exponent $m$ is obtained, 

\begin{equation}
    \begin{aligned}
    0 < m \leq \frac{ \left| \dfrac{1 - \kappa}{1 + \kappa} \right| \mathcal{L}^2}
    {2 \left[\pi \left(1 - \left| \dfrac{1 - \kappa}{1 + \kappa} \right| \right)- \left| \dfrac{1 - \kappa}{1 + \kappa} \right| \mathcal{L} \right]}
    \end{aligned}
    \label{eq:quadratic_bound}
\end{equation}
where the quadratic upper bound applies when $ \mathcal{L}<\frac{\pi(1- \left| \frac{1 - \kappa}{1 + \kappa} \right| )}{\left| \frac{1 - \kappa}{1 + \kappa} \right|}$. Eq. (\ref{eq:quadratic_bound}) shows that for any positive and finite thermal conductivity ratio, the singularity exponent vanishes at least quadratically with the perimeter of the spherical polygon, such that $ m = \mathcal{O}(\mathcal{L}^2)$ when $\mathcal{L} \to 0$.

\begin{figure}
    \centering
    \includegraphics[width=1\linewidth]{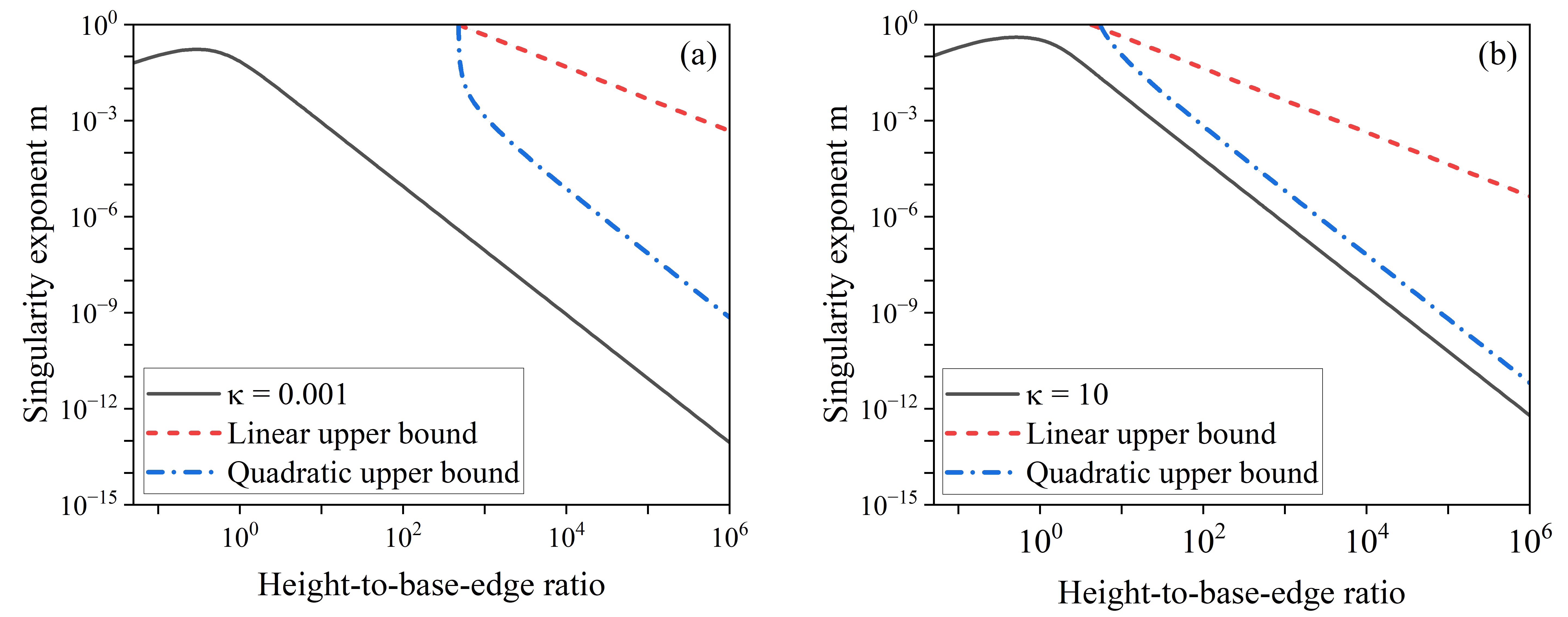}
    \caption{Variation of the heat flux singularity exponent $m$ and its theoretical linear and quadratic upper bounds at the apex of a tetrahedral inhomogeneity with the height-to-base-edge ratio $[0.05, 10^6]$, (a) $\kappa = 0.001$ and (b) $\kappa = 10$.}
    \label{fig:needle}
\end{figure}

To examine the theoretical linear and quadratic upper bounds derived in Eqs. (\ref{eq:needle_bound}) and (\ref{eq:quadratic_bound}), Fig. \ref{fig:needle} compares the numerically evaluated singularity exponent $m$ with the linear and quadratic bounds at the apex of a tetrahedral inhomogeneity, when the height-to-base-edge ratio is in $[0.05, 10^6]$. Note that the singularity exponent $m \in (0, 1)$ is considered. The two theoretical upper bounds are conservative, especially for smaller height-to-base-edge ratios. Since $m \in (0, 1)$, only the portions of the theoretical upper bounds that are applicable and do not exceed unity are plotted. The evaluated singularity exponent remains below the upper bound wherever it applies. The linear upper bound alone is sufficient to show that the singularity exponent $m$ vanishes in the needle-like limit. An interesting phenomenon can be observed when the height-to-base-edge ratio exceeds $10^3$. The curves of the numerically evaluated singularity exponents are approximately parallel to the quadratic upper bounds in the log-log plots, which implies that the quadratic upper bound may capture the actual asymptotic decay rate of the singularity exponent. However, it is emphasized that the numerical results can only demonstrate its approximate trend, which should not be interpreted as rigorous mathematical results. In conclusion, in the needle-like limit, the singularity exponent vanishes for any fixed, finite, and positive thermal conductivity ratio, which implies that the sharper geometry does not necessarily lead to stronger heat flux singularities.

\section{Conclusions}

This paper develops a theoretical framework to evaluate heat flux singularities at polyhedral vertices using Eshelby's equivalent inclusion method. By exploiting the intrinsic features of the heat equation, it shows that the transient and steady-state heat conduction problems share the same singularity exponent. The inhomogeneity is replaced by the matrix and eigen-temperature-gradient, which form the three-dimensional Fredholm integral equation. Using Gauss' theorem and integration by parts, the original three-dimensional equation has been successively reduced to a two-dimensional surface integral equation, and finally to the one-dimensional integral equation along the boundary of the spherical polygon over the unit spherical shell. The explicit separation of material mismatches and the linear integral kernel functions allow the repeated use of a discretized system for various thermal conductivity ratios.

The present formulation successfully recovers our recent work \cite{Yang2026} for two-dimensional singular analysis for triangular sectors, and the two-dimensional and three-dimensional formulations share a similar mathematical structure. However, two fundamental distinctions between the two- and three-dimensional heat flux singularities have been found. The invariance of the singularity exponent under the reciprocal transformation of the thermal conductivity ratio breaks down, although it holds for two-dimensional problems. For a convex polyhedral vertex, the theoretical upper bound for the singularity exponent is derived, which is related to the perimeter of the spherical polygon and the thermal conductivity ratio. For a finite and positive thermal conductivity ratio, the quadratic upper bound gives $m = \mathcal{O}(\mathcal{L}^2)$ as $\mathcal{L} \to 0$. A separate estimate for a perfectly insulated inhomogeneity also gives $m \to 0$ in the needle-like limit, which is substantially different from the square-root singular behavior of the two-dimensional slit-like crack. Therefore, geometric sharpening of a three-dimensional vertex does not necessarily lead to stronger heat-flux singularities.

\section*{CRediT Author Statement}
\textbf{Chunlin Wu}: Conceptualization, Methodology, Data Curation, Validation, Visualization, Writing-original draft; \textbf{Zhenhua Wei}: Resources, Writing-Review \& Editing.

\section*{Acknowledgment}
CW's work is supported by National Natural Science Foundation of China Grant No. 12302086. ZW's work is supported by National Natural Science Foundation of China Grant No. 52471288. 

\appendix 

\section{Discussion on the upper limit of radial integration}
\label{sec:just}

Consider a sufficiently small but fixed radial distance $R$ from the polyhedral vertex, where the polyhedral geometry coincides with that of its associated infinite cone. Without loss of generality, this appendix section considers $r < R / 2$ and $\rho \geq R$ with $c \in [-1, 1]$; the inequality for the distance between the field and source points can be obtained: $r^2 + \rho^2 - 2 r \rho c \geq (\rho - r)^2 \geq \rho^2 / 4$. Accordingly, for the singular exponent $m \in (0, 1)$, the contribution caused by extending the upper limit of the radial integration to infinity satisfies, 

\begin{equation}
    0 \leq \int_{R}^\infty \frac{\rho^{2 - m}}{(r^2 + \rho^2 - 2 r \rho c)^{3/2}} \thinspace d\rho \leq 8 \int_{R}^\infty \rho^{-1 - m} \thinspace d\rho = \frac{8}{m R^m} = \mathcal{O}(1), \quad r \to 0
\end{equation}
where the radial integration of the integral segment outside the sphere of radius $R$ remains bounded as $r \to 0$. Note that the distance between the field point and source point in this integral interval is bounded away from zero. In such a case, it is reasonable to replace the original finite polyhedral inhomogeneity subdomain by the associated infinite polyhedral cone, which can merely introduce bounded contributions, which are negligible for the analysis to determine the leading-order singularity exponent $m$.

\section{Some derivations of Gauss hypergeometric and Beta functions}

\subsection{Reduction of the Appell hypergeometric function to the Gauss hypergeometric function}
\label{sec:reduce}

This appendix section aims to show the equivalence between the two analytical representations of $\mathcal{E}(m, c)$ in the main text, which are given in Eqs. (\ref{eq:apell}) and (\ref{eq:gauss_hyper}), respectively. For the compact notation, this appendix section introduces $g = (1 + c) / 2$ for $c \in[-1, 1)$. Since the variable $w \in [0, 1]$, $4 g w (1 - w) \leq g$ and $4 g w (1- w) \in [0, 1)$. Hence, Eq. (\ref{eq:apell}) can be evaluated using the generalized binomial expansion as follows,

\begin{equation}
    \begin{split}
    \mathcal{E}(m, c) & = \int_0^1 \frac{w^{m - 1} (1 - w)^{2 - m}}{[1 - 4 g w (1 - w)]^{3/2}} \thinspace dw = \sum_{n = 0}^\infty \frac{\left( \frac{3}{2} \right)_n (4 g)^n }{n!} \int_0^1 w^{m + n - 1} (1 - w)^{2 + n - m} \thinspace dw \\
    & = \sum_{n = 0}^\infty \frac{\left( \frac{3}{2} \right)_n (4 g)^n }{n!} \frac{\Gamma(m + n) \Gamma(3 + n - m)}{\Gamma(2 n + 3)}
    \end{split}
\end{equation}
where $(x)_{n} = \Gamma(x + n) / \Gamma(x)$ refers to the Pochhammer symbol. The complete Gamma function has the following properties, $\Gamma(m + n) = \Gamma(m) (m)_n$, $\Gamma(3 + n - m) = \Gamma(3 - m) (3 - m)_n$, $\Gamma(2 n + 3) = \Gamma(3) (3)_{2n} = 2 (3)_{2n}$, and $(3)_{2n} = 4^n (3/2)_n (2)_n$. The above equation reduces to, 

\begin{equation}
    \begin{split}
    \mathcal{E}(m, c) & = \frac{\Gamma(m) \Gamma(3-m)}{2} \sum_{n = 0}^\infty \frac{\left( \frac{3}{2} \right)_n (m)_n (3 - m)_n}{(3)_{2n}} \frac{(4g)^n}{n!} = \frac{\Gamma(m) \Gamma(3-m)}{2} \sum_{n = 0}^\infty \frac{(m)_n (3 - m)_n}{(2)_n} \frac{g^n}{n!} \\%
    & = \frac{\Gamma(m) \Gamma(3-m)}{2} {}_2F_1\left(m, 3 - m; 2; \frac{1+c}{2} \right)
    \end{split}
\end{equation}
where the equivalence between Eqs. (\ref{eq:apell}) and (\ref{eq:gauss_hyper}) has been proved. 

\subsection{Evaluation of the radial integral for the two-dimensional singular analysis}
\label{sec:2d_radial}

When $m \in (0, 1)$ and $\beta \in (0, \pi / 2)$, this appendix subsection introduces $\theta = \pi - 2 \beta$ and $\varphi = 1 / w$. The radial integral in Eq. (\ref{eq:2d_case_eqn}) becomes, 

\begin{equation}
    \begin{split}
    \int_0^\infty \frac{w^{1-m}}{1 + w^2 - 2w\cos 2\beta} \thinspace dw = \frac{1}{2 i \sin \theta} \int_0^\infty \varphi^{m-1}\left(\frac{1}{\varphi + \exp[-i \theta]}-\frac{1}{\varphi + \exp[i \theta]}\right) \thinspace d\varphi 
    \end{split}
\end{equation}
where the above equation can be further simplified as, 

\begin{equation}
    \begin{aligned}
    & \int_0^\infty \frac{\varphi^{m - 1}}{\varphi + \exp[-i \theta]} d \varphi = \frac{\pi}{\sin m\pi} \exp[i (1 -m) \theta], \quad \int_0^\infty \frac{\varphi^{m - 1}}{\varphi + \exp[i \theta]} d \varphi = \frac{\pi}{\sin m\pi} \exp[-i (1 - m) \theta] \\
    & \int_0^\infty \frac{w^{1-m}}{1 + w^2 - 2w\cos 2\beta} \thinspace dw = \frac{ \pi \left[\exp[i (1-m) \theta] - \exp [-i (1-m) \theta] \right]}{2 i \sin \theta \, \sin m\pi} = \frac{\pi \sin[ (1-m) (\pi-2\beta)]}{\sin 2\beta \, \sin m \pi}
    \end{aligned}
\end{equation}

\section{Numerical implementation, convergence, and efficiency tests}
\label{sec:num_conv}

\subsection{Numerical implementation}
To numerically solve the one-dimensional Fredholm integral equation in Eq. (\ref{eq:1d_int}), the arcs $C^L$ ($L = 1, 2, ..., N$) in Fig. \ref{fig:geometry} (a) are discretized, i.e., each arc is divided into $2 P$ segments. The numerical integration is evaluated through Gauss quadrature with $p$ quadrature points. Let $\bm{\alpha}^{L, j}$ and $\zeta^{L, j}$ denote the $j^{th}$ quadrature point and its corresponding weight of the $L^{th}$ arc $C^L$, respectively. The integral equation is enforced at the same quadrature points, which leads to a system of $2 N P p$ equations, namely the Nystrom method \cite{Reinhardt1985}. It should be emphasized that the present work focuses on the construction of the nonlinear one-dimensional eigenvalue problem rather than its numerical implementation. Eq. (\ref{eq:1d_int}) can be solved using other alternative numerical methods, including the boundary integral equation with shape functions, which does not require the integral equation to be satisfied at the quadrature points. 

For a field point $\bm{\alpha}^{J, i}$ on $C^J$, the contribution from $C^L$ involves the weights $\zeta^{L, j}$ of the integration points on $C^L$. The entries of the corresponding $n \times n$ block are given by ($n = 2 Pp$), 

\begin{equation}
    H_{ij}^{J,L}(m) = \frac{\zeta^{L, j}}{4 \pi} \left( \bm{\lambda}^J \cdot \bm{\alpha}^{L, j} \right) \mathcal{E}(m, \bm{\alpha}^{L, j} \cdot \bm{\alpha}^{J, i}), \quad L \neq J
    \label{eq:num_block}
\end{equation}
when $L = J$, the field and source points are located on the same arc, and thus $\bm{\lambda}^J \cdot \bm{\alpha}^{L, j}$ becomes zero. Collecting the unknown arc (edge) density $a(\bm{\alpha}^{L, j})$ into a column vector $\bm{a}^L$, the discretized form equation for a tetrahedral vertex can be written as, 

\begin{equation}
    \begin{bmatrix} 
    \bm{a}^{1} \\ \bm{a}^{2} \\ \bm{a}^{3} 
    \end{bmatrix} = 
    \frac{2 (1 - \kappa) }{1 + \kappa} \underbrace{ \begin{bmatrix} 
    \textbf{0} & \textbf{H}^{12} & \textbf{H}^{13}
        \\ \textbf{H}^{21} & \textbf{0} & \textbf{H}^{23} \\
        \textbf{H}^{31} & \textbf{H}^{32} & \textbf{0}
    \end{bmatrix} }_{\bm{H}(m)}     \begin{bmatrix} 
    \bm{a}^{1} \\ \bm{a}^{2} \\ \bm{a}^{3} 
    \end{bmatrix}
    \label{eq:num_matrix}
\end{equation} 

As Eq. (\ref{eq:num_matrix}) shows, the thermal conductivity ratio $\kappa$ is explicitly separated from the integral coefficient matrix $\bm{H}(m)$, as it appears as an external factor. Hence, for a prescribed polyhedral geometry and a given value of $m$, the same coefficient matrices can be reused for different material properties. The Arnoldi iteration is utilized to calculate the eigenvalue. The convergence and computational efficiency are reported in the following appendix subsections.

\subsection{Convergence and computational efficiency tests}

This appendix subsection provides convergence and computational efficiency tests for the numerical implementation, which also uses the external library Eigen-3.4.0. The tests were performed on a MacBook Pro (14-inch) with an M5 Pro CPU (18 cores) and 48 GB of RAM. Without loss of generality, the tests involve a regular tetrahedral inhomogeneity ($N = 3$). Each arc is divided into $2P$ segments with $p = 11$ Gauss quadrature points per segment, and the total number of unknowns is $66P$.

\begin{table}[htbp]
  \centering
  \caption{Convergence and computational efficiency tests of the heat flux singularity exponent $m$ for a regular tetrahedral inhomogeneity. The number of Gauss quadrature points is $p = 11$, and each arc is divided into $2P$ ($P = 4, 8, 12, 15$) segments. Four thermal conductivity ratios $\kappa = 0.01, 0.1, 10, 100$ are considered.}
  \label{tab:conv_eff}
  \small
  \setlength{\tabcolsep}{2pt}
  \begin{tabular*}{\linewidth}{@{\extracolsep{\fill}}cccccccc@{}}
  \toprule
  $P$ & $66 P$ & \multicolumn{4}{c}{Singularity exponent $m$} & $t$ (s) & RAM (MB) \\
  \cmidrule(lr){3-6}
  & & $\kappa=0.01$ & $\kappa=0.1$ & $\kappa=10$ & $\kappa=100$ & & \\
  \midrule
   4 & 264 & 0.0901 & 0.0702 & 0.3708 & 0.6331 & 0.0554 & 10.779 \\
   8 & 528 & 0.0901 & 0.0702 & 0.3706 & 0.6319 & 0.2225 & 43.118 \\
  12 & 792 & 0.0901 & 0.0702 & 0.3706 & 0.6319 & 1.0972 & 97.017 \\
  15 & 990 & 0.0901 & 0.0702 & 0.3706 & 0.6319 & 1.9183 & 151.586 \\
  \bottomrule
  \end{tabular*}
\end{table}

\section{The needle-like limit of the perfectly insulated case}
\label{sec:insulated_needle}

Although the weakening of the heat flux singularities at increasingly slender vertices has been observed and reported previously, the mathematical characterization requires further investigation. Specifically, it is important to understand whether the singularity exponent approaches a finite positive value or vanishes in the needle-like limit. For instance, for the two-dimensional analysis in Eq. (\ref{eq:2d_trans_det}), when the opening angle $2 \beta \to 0$ and $\kappa$ is positive, the singularity exponent $m$ vanishes. Therefore, the theoretical upper bounds derived for positive and finite $\kappa$ are insufficient to establish the vanishing of $m$ in the needle-like limit when $\kappa = 0$. To address this question, this appendix section derives explicit upper bounds on the singularity exponent for a perfectly insulated inhomogeneity ($\kappa = 0$) and for general convex polyhedral vertices. 

Let $u^0$ represent a nonzero temperature distribution in Eq. (\ref{eq:temp_asy}), and $u^0(r \bm{n}) = r^{1-m} F^0(\bm{n})$. When $\kappa = 0$, Eqs. (\ref{eq:eigen_s}) and (\ref{eq:continuity_F}) provides $\nabla^2 u^0 = 0$ in the exterior side ($\Omega^{0C})$ of the convex cone ($\Omega^{1C}$), and the normal partial derivative of temperature $\partial_{v} u^0 = 0$ on the surfaces, where $\bm{v} = -\bm{\lambda}$ points out of the matrix. Based on the equivalent heat flux condition in Eq. (\ref{eq:etg}), the ETG can be expressed in terms of the temperature gradient as, $u_j^*(\textbf{x}') = u^1_{,j'}(\textbf{x}')$. Using the identity $G_{,j} = -G_{,j'}$ and $G_{,j'j'} = 0$ in $\Omega^1$, Eq. (\ref{eq:int_etg}) can be further expressed as a surface integral, 

\begin{equation}
    u^0(\textbf{x}) = K^0 \int_{\partial \Omega^{1}} G_{,j'}(\textbf{x}, \textbf{x}') \lambda_j(\textbf{x}') u^1(\textbf{x}') \thinspace d\textbf{x}'
\end{equation}
For a field point $\textbf{x} = r \bm{n}$ in the matrix and a source point $\textbf{x}' = \rho \bm{\xi}$ on the interface, continuity of temperature requires $u^1 (\rho \bm{\xi}) = \rho^{1-m} F^0(\bm{\xi})$ for the leading-order component. Following the same dimensional reduction as in Eqs. (\ref{eq:inf_int}) and (\ref{eq:trans_rad}) and using the orthogonality between $\bm{\lambda}(\bm{\xi})$ and $\bm{\xi}$, it can be obtained, 

\begin{equation}
    F^0(\bm {n}) = \frac{1}{4\pi} \int_C (\bm{\lambda}(\bm\xi) \cdot \bm{n}) \mathcal{E}(m,c) \thinspace F^0(\bm{\xi}) \thinspace dl_{\xi}
\end{equation}
Because $|\bm{\lambda}(\bm{\xi}) \cdot \bm{n}| = |\bm{\lambda} (\bm {\xi}) \cdot (\bm{n} - z \bm{\xi})| \leq \mathcal{R}$ as shown in Eq. (\ref{eq:term_2}), the estimations in Eqs. (\ref{eq:term_2}) and (\ref{eq:term_3}) are valid, which provides, 

\begin{equation}
|\bm{\lambda}(\bm{\xi}) \cdot \bm {n}| \left[ \mathcal{E}(m, c) - \mathcal{E}(1, c) \right] \leq 2 \int_0^1 z^{m-1} \thinspace dz = \frac{2}{m}
\end{equation}
Note that $\mathcal{E}(1, c) = 1 / (1 - c)$, the $\bm{\xi}$ is selected as the polar axis, while $\bm{\lambda}(\bm{\xi})$ is the reference direction from the azimuth angle; the following inequality can be obtained, 

\begin{equation}
    \frac{1}{4 \pi} \int_S |\bm{\lambda}(\bm{\xi}) \cdot \bm{n}| \mathcal{E}(m,c) \thinspace dS_n \leq \frac{1}{4 \pi} \int_0^{2 \pi} |\cos \varphi| \thinspace d \varphi \int_0^\pi \frac{\sin^2 \theta}{1 - \cos \theta} \thinspace d\theta + \frac{2}{m}
    =1 + \frac{2}{m}
\end{equation}

Following the procedure as in Eq. (\ref{eq:a_abs_ine}), taking absolute values and interchanging the sequence of integration provides, 

\begin{equation}
    \int_{S \cap \Omega^{0C}} |F^0| \thinspace dS \leq \left( 1 + \frac{2}{m} \right) \int_C|F^0| \thinspace dl
    \label{eq:ins_sphere}
\end{equation}

Now, consider a sphere $B_{s}$ with radius $s$ centered at $\bm{\xi}$ on an open arc of $C$. Since $u^0$ is harmonic, $|u^0|$ is subharmonic, i.e., $\nabla^2 |u^0| \geq 0$ in the weak (distributional) sense. Using Gauss' theorem provides,

\begin{equation}
    0 \leq \int_{B_{s} \cap \Omega^{0C}} \nabla^2 |u^0|\thinspace dV = \int_{\partial B_s\cap\Omega^{0C}} \frac{\partial |u^0|}{\partial s} \thinspace dS \underbrace{- \int_{B_{s} \cap \partial \Omega^{0C}} \bm{\lambda} \cdot \nabla |u^0| \thinspace dS}_{\text{Zero}}
\end{equation}
where the second boundary integral vanishes because the insulated surface does not contribute to any normal heat flux. Because $\frac{\partial |u^0|}{\partial s} = \frac{\textbf{x} - \bm{\xi}}{s} \cdot \nabla |u^0|$, multiplying the above inequality by $s$ and integrating over concentric spherical shell yields $ \int_{B_s\cap\Omega^{0C}} (\textbf{x}-\bm\xi)\cdot\nabla|u^0| \thinspace dV \geq 0$. For a convex polyhedral cone, any point $\textbf{x} = r \bm{n}$ on a conical surface satisfies $\textbf{x} \cdot \bm{\lambda}(\bm{n}) = 0$ and $\bm{\xi} \cdot \bm{\lambda}(\bm{n}) \leq 0$ on each surface. Therefore, $(\textbf{x}-\bm\xi) \cdot (-\bm{\lambda}(\bm{n})) \leq 0$, where $-\bm{\lambda}(\bm{n})$ is the outward unit normal of the matrix. 

Note that $\nabla \cdot [(\textbf{x} - \bm{\xi}) |u^0|] = 3 |u^0| + (\textbf{x} - \bm{\xi}) \cdot \nabla |u^0|$, where $\nabla \cdot (\textbf{x} - \bm{\xi}) = 3$. Hence, using Gauss' theorem, one can obtain, 

\begin{equation}
\begin{aligned}
    \int_{B_{s} \cap \Omega^{0C}} \nabla \cdot [(\textbf{x} - \bm{\xi}) |u^0|] \thinspace dV  = 3 \int_{B_{s} \cap \Omega^{0C}} |u^0| \thinspace dV + \underbrace{\int_{B_{s} \cap \Omega^{0C}} (\textbf{x} - \bm{\xi}) \cdot \nabla |u^0| \thinspace dV}_{\geq0} \\
    3 \int_{B_{s} \cap \Omega^{0C}} |u^0| \thinspace dV  \leq \int_{B_{s} \cap \Omega^{0C}} \nabla \cdot [(\textbf{x} - \bm{\xi}) |u^0|] \thinspace dV \leq s \int_{\partial B_{s} \cap \Omega^{0C}} |u^0| \thinspace dS = s \frac{d}{ds} \int_{B_{s} \cap \Omega^{0C}} |u^0| \thinspace dV
\end{aligned}
\end{equation}
Dividing both sides by $s^{4}$ and applying the product rule provides, $\frac{d}{ds} \left[ \frac{1}{s^{3}} \int_{B_s \cap \Omega^{0C}} |u^0| \thinspace dV \right] \geq 0$. Since $\bm{\xi}$ lies on an open arc of $C$, when $s$ is sufficiently small, the small sphere $B_{s}$ is bisected by the planar surface. Hence, the matrix occupies a half-sphere of volume $2 \pi s^3 / 3$. Moreover, for any $\textbf{x} \in B_{1}$, the triangle inequality gives $r = |\textbf{x}| \leq |\textbf{x}-\bm{\xi}| + |\bm{\xi}| \leq 2$. Using the above monotonicity provides,

\begin{equation}
    \begin{aligned}
    \frac{2\pi}{3} | F^0(\bm{\xi}) | & = \lim_{s \to 0} \frac{1}{s^3} \int_{B_s \cap \Omega^{0C}} |u^0| \thinspace dV \leq \int_{B_1 \cap \Omega^{0C}} |u^0| \thinspace dV 
    \leq \int_{S \cap \Omega^{0C}} \int_0^2 r^{1-m}|F^0(\bm{n})|r^2 \thinspace dr \thinspace dS \\
    \\ & \int_{S \cap \Omega^{0C}} \int_0^2 r^{1-m}|F^0(\bm{n})|r^2 \thinspace dr \thinspace dS = \frac{2^{4-m}}{4-m} \int_{S \cap \Omega^{0C}}|F^0(\bm{n})| \thinspace dS \leq 4 \int_{S \cap \Omega^{0C}} |F^0(\bm{n})| \thinspace dS
    \end{aligned}
\end{equation}
Integrating along $C$ and using the inequality in Eq. (\ref{eq:ins_sphere}), the following inequality can be obtained, 

\begin{equation}
    \int_C |F^0(\bm{\xi})| \thinspace dl_\xi \leq \frac{6 \mathcal L}{\pi} \int_{S \cap \Omega^{0C}} |F^0(\bm{n})| \thinspace dS \leq \frac{6 \mathcal L}{\pi}
    \left( 1 + \frac{2}{m} \right) \int_C |F^0(\bm{\xi})| \thinspace dl_{\xi}
\end{equation}
Since $F^0$ is nontrivial, Eq. (\ref{eq:ins_sphere}) implies that $\int_C |F^0(\bm{\xi})| \thinspace dl_\xi > 0$. Canceling the common integral factor provides, 

\begin{equation}
    0 < m \leq \frac{6 \mathcal{L}}{\pi} ( m + 2 ) \leq \frac{18 \mathcal{L}}{\pi} 
\end{equation}

Therefore, the heat flux singularity exponent also vanishes in the needle-like limit for convex polyhedral inhomogeneities when $\kappa = 0$.

\end{document}